\documentclass[11pt,a4paper]{article}

\usepackage[T1]{fontenc}
\usepackage{amsmath,amssymb}
\usepackage{graphicx}
\usepackage{booktabs}
\usepackage{jheppub}
\makeatletter
\gdef\@fpheader{}
\makeatother
\usepackage{xcolor}
\usepackage{siunitx}

\newcommand{\CP}{\ensuremath{C\!P}}

\newcommand{\Dp}{D^{+}}
\newcommand{\Dm}{D^{-}}
\newcommand{\Acp}{A_{\CP}}
\newcommand{\Ahat}{\hat{A}_{\CP}}
\newcommand{\zor}{z_{\rm or}}
\newcommand{\Scp}{S_{\CP}}
\newcommand{\ScpPhys}{physics~$\Scp$}
\newcommand{\Fstd}{\mathcal{F}_{\rm std}}

\newcommand{\Famp}{\mathcal{F}_{\rm amp}}
\newcommand{\sOnexgbtThreeNFourcrossfitFivesd}{1.45}
\newcommand{\sOnexgbtThreeNFourcrossfitFivesderr}{0.07}
\newcommand{\sOnexgbtThreeNFourcrossfitFivesize}{10.0}
\newcommand{\sOnexgbtThreePermcrossfitFivesd}{1.46}
\newcommand{\sOnexgbtThreePermcrossfitFivesderr}{0.05}
\newcommand{\sOnexgbtThreePermcrossfitFivesize}{13.8}
\newcommand{\sOnePermNlabel}{500}
\newcommand{\sOneNnulls}{50}
\newcommand{\sTwoNref}{200\,000}
\newcommand{\sTwoClfSkewMax}{0.035}
\newcommand{\sTwoGpdZThreeFive}{0.30}
\newcommand{\sFiveEpsLzeroBdtZTen}{0.49}
\newcommand{\sFiveEpsLzeroMlpZTen}{0.62}
\newcommand{\sFiveEpsLoneBdtZTen}{0.62}
\newcommand{\sFivebBdtZTen}{0.62}
\newcommand{\sFivebMlpLzeroBigZTen}{0.61}
\newcommand{\sFivebMlpLfourBigZTen}{0.83}
\newcommand{\sFivebAvgBdtMlpZTen}{0.66}
\newcommand{\sNineEpsStouffer}{0.59}
\newcommand{\sTenNnull}{264}
\newcommand{\sTenNOne}{2.6}
\newcommand{\sTenSOne}{96}
\newcommand{\sTenNTwo}{5.3}
\newcommand{\sTenSTwo}{96}
\newcommand{\sTenNFour}{10.6}
\newcommand{\sTenSFour}{48}
\newcommand{\sTenNSixteen}{42.4}
\newcommand{\sTenSSixteen}{24}
\newcommand{\sTenRatioMlpMin}{0.93}
\newcommand{\sTenRatioMlpMax}{1.16}
\newcommand{\sTenRatioXgbMax}{0.30}
\newcommand{\sTenRatioFullMin}{0.78}
\newcommand{\sTenRatioFullMax}{0.98}
\newcommand{\sTenRatioMlpMomMin}{1.20}
\newcommand{\sTenRatioMlpMomMax}{1.34}
\newcommand{\sTenRatioEtMin}{0.53}
\newcommand{\sTenRatioEtMax}{0.61}
\newcommand{\sTenNullSdMin}{0.88}
\newcommand{\sTenNullSdMax}{1.02}
\newcommand{\sTenMlpMomPthreeFour}{0.88}
\newcommand{\sTenMomPthreeFour}{0.77}
\newcommand{\sTwNperm}{100\,000}
\newcommand{\sTwNpermExpt}{500}
\newcommand{\sTwNzs}{5\,000}
\newcommand{\sTwStoufRatioThree}{1.4}
\newcommand{\sTwStoufRatioFour}{3}
\newcommand{\sTwZsExpThree}{6.7}
\newcommand{\sTwZsNexpt}{500}
\newcommand{\sTwRingBdtSkew}{0.28}
\newcommand{\sTwRingBdtGtThree}{20}
\newcommand{\sTwRingMlpSkew}{0.23}
\newcommand{\sTwRingMlpGtThree}{18}
\newcommand{\sTwPowFullThree}{0.68}
\newcommand{\sTwPowThreeThree}{0.67}
\newcommand{\sTwPowStoufThree}{0.64}
\newcommand{\sTwPowBdtThree}{0.61}
\newcommand{\sTwPowScpThree}{0.58}
\newcommand{\sTwVHkNdraws}{40\,000\,000}
\newcommand{\sTwVHkFullGtFour}{1281}
\newcommand{\sTwVHkExpFour}{1\,267}
\newcommand{\sTwVHkFullGtFive}{13}
\newcommand{\sTwVHkExpFive}{11.5}
\newcommand{\sThrEffBonf}{0.77}
\newcommand{\sThrRobOwnAmp}{0.63}
\newcommand{\sThrRobOwnBonf}{0.70}
\newcommand{\sThrRobOwnFull}{0.65}
\newcommand{\sFtCalSlopeMin}{0.996}
\newcommand{\sFtCalSlopeMax}{1.011}
\newcommand{\sFifXgbRatioMomTuned}{0.81}
\newcommand{\sFifMlpGainSixteen}{14}
\newcommand{\shEffScp}{0.48}
\newcommand{\shEffEt}{0.43}
\newcommand{\shEffBdt}{0.53}
\newcommand{\shEffFull}{0.59}
\newcommand{\shEffMinFull}{0.45}
\newcommand{\shEffAmp}{0.78}
\newcommand{\shEffMinAmp}{0.75}
\newcommand{\shRatioBdt}{1.10}
\newcommand{\shWinsBdt}{7}
\newcommand{\shWinsMlp}{9}
\newcommand{\shRatioFull}{1.22}
\newcommand{\shWinsFull}{8}
\newcommand{\shScpPhiPhase}{0.50}
\newcommand{\shBdtPhiPhase}{0.47}
\newcommand{\shMlpPhiPhase}{0.31}
\newcommand{\shFullPhiPhase}{0.47}
\newcommand{\shBdtKappaMag}{0.46}
\newcommand{\shMlpKappaMag}{0.54}
\newcommand{\shRBdtMlp}{0.56}
\newcommand{\shNnull}{600}
\newcommand{\shNcpv}{600}
\newcommand{\shNperCell}{10}
\newcommand{\shZrhoSlopeBdt}{0.98}
\newcommand{\shZrhoSlopeMlp}{0.98}
\newcommand{\shHsNbins}{16}
\newcommand{\shHsMinCell}{500}
\newcommand{\shHsKappaBdtRingRhoMap}{0.78}
\newcommand{\shHsKtwoMlpRingRho}{0.82}
\newcommand{\shHsKappaMlpRingRho}{0.60}
\newcommand{\shHsKappaMlpRingRhoMap}{0.69}
\newcommand{\shHsKtwoMlpProgRho}{0.66}
\newcommand{\shHsKappaMlpProgRho}{0.48}
\newcommand{\shHsKappaMlpProgRhoMap}{0.81}
\newcommand{\shHsKappaQuadRho}{0.83}
\newcommand{\shHsKappaQuadRhoMap}{0.88}
\newcommand{\shHsKtwoZor}{20}
\newcommand{\shHsKtwoNcells}{160}
\newcommand{\shHsKtwoNmed}{23}
\newcommand{\shHsKtwoErr}{0.0067}
\newcommand{\shHsKtwoSd}{0.0072}
\newcommand{\shHsKappaSd}{0.0074}

\title{Classifier two-sample tests for searches for
       \texorpdfstring{$C\!P$}{CP} violation in multibody decays}
\author{F.L. Souza de Almeida$^{1,4}$, R. Silva Coutinho$^{2,4}$, J. Eschle$^{3,4}$, C. Marín Benito$^{1}$, A. Rodriguez i Reus$^{1}$}
\affiliation{$^1$Universitat de Barcelona, Barcelona, Spain}
\affiliation{$^2$Centro Brasileiro de Pesquisas Físicas, Rio de Janeiro, Brasil}
\affiliation{$^3$European Organization for Nuclear Research (CERN), Meyrin, Switzerland}
\affiliation{$^4$Syracuse University, Syracuse,
United States}
\date{}

\emailAdd{fsouzade@cern.ch}

\abstract{
       Charge-Parity (CP) violation is a necessary ingredient to explain the observed matter–antimatter asymmetry of the Universe, yet the known sources within the Standard Model are insufficient to account for its magnitude. This motivates the search for CP-violating effects in a wide range of decay processes. Of particular interest are those where interference effects and other final-state interactions can potentially generate localised asymmetries across the decay phase space, which may be significantly larger than the corresponding phase-space–integrated effects. Traditional model-independent methods to probe CP symmetry in such decays typically rely on low-dimensional representations of the phase space, limiting their sensitivity in high-dimensional scenarios.

       We present a proof-of-concept study of tests in which the local asymmetry is learnt from
the data, by a classifier or by a linear model on bases learnt without labels, and
turned into a global test with an exact or permutation null distribution. No binning,
kernel or amplitude model is needed, and the tests apply unchanged in any dimension. 
The proposed methodology is validated using simulated samples of $D^+\rightarrow K^-K^+\pi^+$ and $B^0\to K^+\pi^-\mu^+\mu^-$ decays with injected CP violation effects. Although the new tests use no information on the decay dynamics, they are as sensitive as, or more sensitive than, established tests that do. For the three-body decay, the test on label-free bases attains \shRatioFull{} times the mean efficiency of a binned test with bin boundaries informed by the resonant structure. In the five-dimensional phase space of the four-body decay, its combination with a classifier gives a mean significance $12$--$32\%$ higher than that of an angular-moment test built from the expected partial-wave content.}
\begin{document}
\maketitle
\flushbottom

\section{Introduction}
\label{sec:introduction}

The imbalance between matter and antimatter in the Universe remains one of the main open questions in physics. The violation of charge-parity (\CP{}) symmetry in particle interactions is considered essential to explain this asymmetry and is well established in the decays of K and B mesons~\cite{Christenson:1964fg,BaBar:2001pki,Belle:2001zzw}. More recently, the LHCb experiment has also observed \CP{} violation in D meson~\cite{LHCb:2019hro} and $\Lambda_b$ baryon~\cite{LHCb:2025ray} decays. So far, all measurements are consistent with the Standard Model (SM) predictions, in which \CP{} violation arises from an irreducible complex phase in the Cabibbo-Kobayashi-Maskawa (CKM) quark-mixing matrix~\cite{Cabibbo:1963yz,Kobayashi:1973fv}. However, this phase alone is insufficient to account for the observed matter-antimatter imbalance, reinforcing the need for new sources of \CP{} violation beyond the SM~\cite{Sakharov:1967dj,Gavela:1993ts,Gavela:1994dt,Huet:1994jb}.

Multibody decays offer unique advantages for \CP{} asymmetry studies. Depending on the underlying \CP{} violation mechanism, localised asymmetries in the decay phase space can be significantly larger than the integrated value, as observed in several $B^+$ decays~\cite{LHCb:2013ptu,LHCb:2013lcl,LHCb:2022nyw}.  

Both binned and unbinned methods are available for model-independent
searches for \CP{} violation in multibody decays. Binned methods, such as
the Miranda method~\cite{Miranda,LHCb:2011ab}, can lose sensitivity when
asymmetries of opposite sign fall within the same bin. Finer binning can
resolve such structures, but maintaining adequate populations per bin
becomes increasingly difficult in higher-dimensional phase spaces.
Unbinned methods, such as the Energy
Test~\cite{Aslan:2005,Williams:2011cd,LHCb:2014nnj}, avoid the need for
binning, but their sensitivity depends on how the choice of distance
metric and kernel scale captures the structure of the asymmetry across
the phase-space coordinates.

Motivated by these challenges, we introduce an unbinned approach that
uses boosted decision trees, neural networks, or linear models on bases
learned from charge-summed data to search for differences between
particle and antiparticle distributions. The approach is applicable to
multibody decays of arbitrary multiplicity. It provides a global
$p$-value for the hypothesis of \CP{} symmetry and allows local
differences to be mapped across the multidimensional phase space.

This work is a proof of concept, made of validity and sensitivity studies on
simulated samples without background contamination or detector efficiencies. The tests are studied on
twenty \CP{}-violating scenarios of the three-body decay $\Dp\to K^-K^+\pi^+$, where the
binned test with a physics-motivated binning is at its best, and on the four-body decay
$B^0\to K^+\pi^-\mu^+\mu^-$, where the phase space has five independent variables and no natural binning. The
emphasis is on tests that use as little knowledge of the resonant structure as possible;
we show that adding information from an amplitude model increases the power, but do not
study it in detail. Sensitivity is quoted relative to the optimal test, which makes it
largely independent of the chosen size of the effect, but not of the decay, of the
component that carries the \CP{} violation or of the sample size. The numbers reported here
therefore are not predictions for measurements and only describe the specific scenarios studied. 
The same conditions for test validity are expected to apply to other
decay modes. The qualitative behaviour of the methods, including the
dependence of their sensitivity on the information available to the
learner, is also expected to generalise.
\section{Method}
\label{sec:method}

Consider a decay $X \to f$ and its \CP{}-conjugate $\bar X \to \bar f$. Let
$x \in \mathbb{R}^d$ denote a set of kinematic variables that parametrise the decay
phase space (e.g.\ invariant masses and angles), and
\[
p_+(x) \equiv p(x \mid X),
\qquad
p_-(x) \equiv p(x \mid \bar X)
\]
the corresponding phase-space probability density functions (PDFs). The null
hypothesis of \CP{} symmetry and its alternative are
\begin{equation}
H_0: \quad p_+(x) = p_-(x) \quad \forall x,
\qquad
H_1: \quad p_+(x) \neq p_-(x) \quad \text{for some } x.
\end{equation}
The problem is a two-sample test for equality of multivariate distributions. Only the
\emph{shapes} of the two distributions are compared: a difference in the total yields,
which can be produced by production or detection asymmetries, is not considered
evidence of \CP{} violation in this study.

\subsection{Reference methods}

\subsubsection{The Miranda method}
In the Miranda method~\cite{Miranda}, the particle and antiparticle phase spaces are
divided in $M$ bins. With $N_i$ and $\bar N_i$ the particle and
antiparticle counts in bin $i$, the local significances and the global statistic are
\begin{equation}
    \Scp^i =
    \frac{N_i-\alpha\bar{N}_i}
         {\sqrt{N_i+\alpha^2\bar{N}_i}},
    \qquad
    \alpha=\frac{\sum_iN_i}{\sum_i\bar N_i},
    \qquad
    \chi^2 = \sum_{i=1}^{M}\left(\Scp^i\right)^2,
    \label{eq:scp}
\end{equation}
where $\alpha$ removes the difference in the overall normalisation. We refer to this
test as the binned test, $\Scp$. Under $H_0$ and
for sufficiently populated bins, $\chi^2$ follows a $\chi^2$ distribution with $M-1$
degrees of freedom. The map of $\Scp^i$ shows where the asymmetry is
located. The sensitivity depends strongly on the binning: with too many bins the
local significances are diluted, with too few, asymmetries of opposite sign cancel. The
binning can be designed from the known resonant structure, which becomes increasingly difficult as the dimension of the phase space grows, and reframes the test as model-dependent.

\subsubsection{The Energy Test}
\label{sec:energy_test}

The Energy Test~\cite{Aslan:2005,Williams:2011cd} is an unbinned two-sample test.
With a kernel $\psi$ of the distance between two events, its statistic is
\begin{equation}
T=\frac{1}{2n_+^2}\sum_{i,j\in+}\psi_{ij}+\frac{1}{2n_-^2}\sum_{i,j\in-}\psi_{ij}
-\frac{1}{n_+n_-}\sum_{i\in+,\,j\in-}\psi_{ij},\qquad
\psi_{ij}=e^{-|x_i-x_j|^2/2\delta^2},
\label{eq:energy_test}
\end{equation}
where $n_+$ ($n_-$) is the total number of particle (antiparticule) events.
T is large when events of the same charge are closer to each other than to
events of the other charge. The length scale $\delta$ sets the resolution, and the
null distribution is obtained by permuting the labels. For large samples the double
sums are approximated with random Fourier features of the Gaussian kernel, which makes
$T$ a quadratic form in the labels with a generalised-$\chi^2$ null.

\subsection{From reference tests to data-driven methods}
\label{sec:common}

The sensitivity of the Miranda method and the Energy Test depends on
how well the binning or kernel resolves local asymmetries across phase
space. The following sections describe two new methods to use the data to
construct alternative tests. In the first, a classifier learns a score
sensitive to charge differences on a training sample, and the score is
tested on held-out events (Sections~\ref{sec:ahat}--\ref{sec:learners}). In the second, a basis is
constructed from the phase-space coordinates alone, without using the
charge labels. The basis is then held fixed while its association with
the charge labels is tested using all events
(Section~\ref{sec:frozen_method}).

\subsection{Learnt local asymmetry}
\label{sec:ahat}

For a single event at $x$, the optimal statistic to discriminate $H_1$ from $H_0$ is
the log-likelihood ratio $\ell(x)=\log[p_+(x)/p_-(x)]$~\cite{NeymanPearson:1933}, and
the local \CP{} asymmetry is
\begin{equation}
  \Acp(x)\equiv\frac{p_+(x)-p_-(x)}{p_+(x)+p_-(x)}=\tanh\frac{\ell(x)}{2}.
  \label{eq:acp}
\end{equation}
Although the densities are unknown, a classifier trained to separate particle from
antiparticle candidates estimates $s(x)=P(X|x)$. By Bayes' theorem,
$\mathrm{logit}\,s(x)=\ell(x)+\log(\pi_+/\pi_-)$, with $\pi_\pm$ the class fractions of
the training sample~\cite{Cranmer:2015bka}. Subtracting the logarithm of the observed
yield ratio gives the estimated local asymmetry
\begin{equation}
  \Ahat(x)=\tanh\left\{\tfrac12\left[\mathrm{logit}\,s(x)-\log\frac{N_+}{N_-}\right]\right\},
  \label{eq:ahat}
\end{equation}
which is insensitive to the integrated charge asymmetry. Any other estimate of $\Acp$,
for instance a linear model on a set of basis functions, can be used in the same way.

\paragraph{Test statistic.} A natural choice for the test statistic is the summed log-likelihood of the classifier
on the test sample,
\begin{equation}
  T_{\rm LL}
  = \sum_{i=1}^{N}
    \left[y_i\log s_i+(1-y_i)\log(1-s_i)\right],
  \qquad
  y_i=\frac{1+q_i}{2},\qquad s_i=s(x_i),
\end{equation}
where $q_i=+1$ for particle candidates and $q_i=-1$ for antiparticle
candidates. For fixed scores and fixed charge counts, $T_{\rm LL}$
differs from $\tfrac12\sum_i q_i\,\mathrm{logit}(s_i)$ by a term
that is constant under label permutations. Subtracting the training
log-prior odds from each logit also changes the statistic only by
a constant under these permutations. The prior-corrected logit is
$2\,\operatorname{artanh}\!\bigl(\Ahat(x_i)\bigr)$, so for small
$\lvert\Ahat\rvert$ the leading term is linear in the estimated local
asymmetry.

Other two-sample statistics can be constructed from the classifier
output. The area under the ROC curve measures how often a particle
candidate ranks above an antiparticle candidate~\cite{hanley1982roc}. The Kolmogorov--Smirnov~\cite{smirnov1948ks,hodges1958ks}
and Anderson--Darling~\cite{scholz1987anderson} statistics compare the empirical score
distributions, with the latter giving greater weight to the tails.
The maximum mean discrepancy (MMD)~\cite{gretton2012mmd} compares the score distributions
through a kernel. A binned alternative applies the $\chi^2$ statistic
of Eq.~(\ref{eq:scp}) to quantile bins of $\Ahat$ defined from the
charge-summed test sample. These statistics can be calibrated by permuting the charge labels
while holding the classifier scores fixed~\cite{phipson2010permutation}, with the accuracy of
analytical null approximations in the far tail depending on the
particular statistic.

For the comparisons presented in this document, the primary statistic used is a standardised
linear statistic based on $\Ahat$. For the $N$ tested candidates, with
$c_i=\Ahat(x_i)-\overline{\Ahat}$ the centred scores, we have
\begin{equation}
  T=\sum_{i=1}^{N}q_i c_i,
  \qquad
  \mathrm{Var}_{\rm perm}(T)
  =\frac{\sum_i(q_i-\bar q)^2}{N-1}\sum_{i=1}^{N}c_i^2,
  \qquad
  z=\frac{T}{\sqrt{\mathrm{Var}_{\rm perm}(T)}} .
  \label{eq:z}
\end{equation}
The signed sum allows local excesses of particles and antiparticles
to contribute in the same direction when their signs agree with the
learnt asymmetry pattern. The statistic is invariant under
$\Ahat\to a\Ahat+b$ for $a>0$, so a common offset or a positive
rescaling of the estimated asymmetry leaves $z$ unchanged.

When the scores are fixed independently of the test labels and the
labels are exchangeable under $H_0$, that is, every assignment of
the observed charge labels to the candidates is equally probable,
the conditional null distribution
is given exactly by permuting the labels at fixed charge counts. This
holds for both balanced and imbalanced samples. The permutation mean
of $T$ is zero, and its variance is given analytically by
Eq.~(\ref{eq:z}). The statistic can therefore be computed and
standardised in a single pass through the test sample, with no Monte
Carlo permutations needed to estimate its null mean or variance.

With $\Ahat=\Acp$, the linear statistic is the leading-order term of
the log-likelihood ratio for the specified asymmetry alternative.
This test is referred to as the \emph{oracle}, and its significance
is denoted by $\zor$. The choice of $z$ was fixed before the method
comparisons. The alternative statistics serve as cross-checks
(Section~\ref{sec:cpv_response}).

\paragraph{Statistical efficiency relative to the optimal test.}
Assume equal class fractions and treat the learnt score function
$\Ahat$ as fixed, evaluated on an independent test sample. At a given phase-space point $x$, the conditional expectation of the charge label $q \in \{-1,1\}$ is
\[
  \mathbb{E}_{q\mid x}[q]
  = P(q=+1\mid x) - P(q=-1\mid x)
  = \Acp(x).
\]

For small asymmetries and large samples, the expectation of $T$ under the alternative and its leading-order variance are
\[
  \mathbb{E}[T]\simeq N\,\mathrm{Cov}(\Ahat,\Acp),
  \qquad
  \mathrm{Var}(T)\simeq N\,\mathrm{Var}(\Ahat),
\]
where the covariance and variance on the right-hand side are computed over the charge-summed phase-space distribution.
It follows that
\begin{equation}
  \mathbb{E}[z]\simeq\rho\,\zor,
  \qquad
  \rho\equiv\mathrm{corr}(\Ahat,\Acp),
  \qquad
  \zor=\sqrt{N}\,\sigma(\Acp).
  \label{eq:rho}
\end{equation}
Thus, to leading order, $\rho$ gives the fraction of the expected
oracle significance retained by the learnt score. This fraction can
decrease through approximation error, when the model cannot represent
$\Acp$, or through estimation error arising from fluctuations in the
training sample.

If $\Acp$ is a linear combination of $p$ basis functions that are
orthonormal under the charge-summed phase-space distribution, and
the coefficients fitted on $n_{\rm tr}$ events fluctuate by similar
amounts in all directions, a signal-to-noise estimate gives
\begin{equation}
  \rho^2\simeq\frac{z_{\rm tr}^2}{z_{\rm tr}^2+p},
  \qquad
  z_{\rm tr}^2\equiv\zor^2\,\frac{n_{\rm tr}}{N}.
  \label{eq:pcount}
\end{equation}
Here $z_{\rm tr}$ is the expected oracle significance for a sample of
the training size. This approximation illustrates how the information
available in the training sample limits the number of directions that
can be learnt reliably. In the pseudo-experiments, the efficiency is
reported as $\varepsilon=\langle z\rangle/\langle\zor\rangle$, with
both averages taken over the same ensemble.

\subsection{Training scheme and null distribution}
\label{sec:classifier}

Under $H_0$, the charge labels are exchangeable conditional on the
phase-space coordinates of all candidates and the two class counts. When the
scores are constructed independently of the test labels, the
conditional null distribution of $T$ is obtained by permuting those
labels while holding the scores fixed. Its mean is zero and its
variance is given exactly by Eq.~(\ref{eq:z}). The standardised
statistic $z$ is asymptotically standard normal when both class
fractions remain bounded away from zero and no individual score
dominates the sum.

Let $N_-$ be the number of negative labels and let
$\mu_3=N^{-1}\sum_i c_i^3$ be the third central moment of the fixed
scores. Since $T=-2\sum_{i:q_i=-1}c_i$, its third permutation cumulant is
\begin{equation}
  \kappa_3(T)
  =-8\,\frac{N_-(N-N_-)(N-2N_-)}
             {(N-1)(N-2)}\,\mu_3.
\end{equation}
For balanced samples, the permutation distribution is exactly
symmetric under reversal of all labels. For imbalanced samples,
$\kappa_3(T)/\mathrm{Var}_{\rm perm}(T)^{3/2}$ quantifies its skewness.
The analytical moments allow $z$ to be standardised without Monte
Carlo permutations.

Four training and evaluation schemes are considered when a single
sample is available.
\begin{itemize}
  \item \textbf{Single split.} A fraction of the sample is used to
    train the classifier, and the remaining events are used to
    evaluate $T$. Conditional on the trained classifier, the
    test-sample coordinates and the class counts, permuting the
    test labels gives the exact null distribution.

  \item \textbf{Cross-fitting.} The sample is divided into $K$ folds,
    each scored by a model trained on the other $K-1$ folds. The
    scores in one fold depend on the labels in the other folds.
    Reciprocal training links can induce positive correlations
    between fold contributions to $T$, so calibration by permuting
    the labels across all folds with fixed scores can underestimate the null
    variance and yield anti-conservative $p$-values, which reject
    $H_0$ more often than the nominal rate.

  \item \textbf{Progressive cross-fitting.} Fold $k$ is scored by
    a model trained only on folds $1,\ldots,k-1$. The fold statistics
    are combined as
    \[
      Z=\frac{\sum_{k=2}^{K}w_k z_k}
              {\sqrt{\sum_{k=2}^{K} w_k^2}},
    \]
    using $K=10$ and prespecified weights $w_k\propto\sqrt{n_k}$,
    where $n_k$ is the size of fold $k$. Conditional on the preceding
    folds and on the coordinates and class counts of fold $k$, the
    permutation mean and variance of $z_k$ are zero and one,
    respectively. The fold statistics are therefore uncorrelated
    under $H_0$, and $Z$ has unit null variance. For fixed $K$,
    conditional asymptotic normality in each test fold gives the
    corresponding normal approximation for $Z$.

  \item \textbf{Ring training.} For $K\geq3$, fold $k$ is scored
    by a model trained only on fold $k+1$, with the indices taken
    modulo $K$. All events enter the statistic $T$, which sums the contributions of all folds. The cyclic
    assignment removes the reciprocal training links of ordinary
    cross-fitting, while the fold contributions remain dependent.
    In the benchmarks, the null width agrees with the fixed-score
    variance estimate, and the upper tail is heavier than predicted
    by the normal approximation (Section~\ref{sec:tail}).
\end{itemize}
The random seeds, input variables, hyperparameters and test statistic
are fixed before the test is applied.

\subsection{Learners}
\label{sec:learners}

Two classifier architectures are considered:
\begin{itemize}
  \item \textbf{Boosted decision trees (BDT).} An ensemble of 100
    depth-one trees is trained with logistic loss using
    \textsc{XGBoost}~\cite{xgboost}. The minimum leaf size is scaled with the size
    of the training sample, as described below.
  \item \textbf{Multilayer perceptron (MLP).} The network has three
    fully connected hidden layers of 64 units each and is trained
    with per-event weight decay using \textsc{PyTorch}~\cite{paszke2019pytorch}. The classifier output is averaged
    over three independent initialisations.
\end{itemize}

Both classifiers use kinematic inputs. For the three-body decay, the
MLP takes the Dalitz-plot coordinates as inputs, while the BDT uses
the feature set $\Fstd$, which includes invariant masses,
helicity-angle cosines and functions of these quantities. Some of
these functions use the masses and widths of the two main vector
resonances, the $K^*(892)^0$ and the $\phi(1020)$. Because an ensemble of depth-one trees is additive in
its input features on the logit scale, features that combine
kinematic variables allow the BDT to represent interference patterns
involving their joint dependence. For the four-body decay, both
classifiers use the five phase-space coordinates or simple angular
functions of them. The full configurations are given in
Appendix~\ref{app:classifier}.

\paragraph{Regularisation at different training sample sizes.}
For a fixed asymmetry shape and a fixed oracle significance $\zor$,
the magnitude of the injected asymmetry scales as $N^{-1/2}$, while
the charge-label fluctuations per event remain of order unity.
The regularisation is therefore specified as a function of the
training sample size to control the effect of these fluctuations.
For the BDT, the minimum fraction of training events
required on either side of a split is held fixed across sample sizes.
For the MLP, the weight decay and the number of training epochs are
set separately at each training sample size
(Appendix~\ref{app:classifier}). Hyperparameters are selected using
dedicated pseudo-experiments kept separate from those used to
evaluate performance. In an application to data, the hyperparameters
can be fixed using simulation or a data subset excluded from the
final test.

\subsection{A quadratic test on all events}
\label{sec:frozen_method}

The split-sample approach separates the learning of the
asymmetry pattern from its statistical evaluation. While
this separation ensures an independent evaluation of the
learnt score, it reduces the number of events available
for each task, as illustrated by Eq.~(\ref{eq:pcount}). An alternative is to separate the construction of the
phase-space representation from the estimation of the
asymmetry itself. If the representation is constructed
without using the charge labels, it can be held fixed
under label permutations, allowing all events to enter
the test.

Let $u_i=q_i-\bar q$ denote the charge label of candidate $i$
after subtracting the mean charge $\bar q=N^{-1}\sum_i q_i$
of the combined particle and antiparticle sample.
Let $g(x_i)$ be a vector of $p$ basis functions evaluated at
the phase-space coordinates of candidate $i$. Each basis
function is centred by subtracting its mean over the combined
sample.

We seek to describe the local asymmetry pattern through a
linear combination of these basis functions,
$f_{\boldsymbol{\beta}}(x)=\boldsymbol{\beta}^{\mathsf T}g(x)$,
where $\boldsymbol{\beta}$ denotes the coefficients of the
expansion. These coefficients are determined by minimising
the penalised least-squares objective
\begin{equation}
  \mathcal{L}_\lambda(\boldsymbol{\beta})
  = \sum_{i=1}^{N}
    \left[u_i-\boldsymbol{\beta}^{\mathsf T}g(x_i)\right]^2
    + \lambda N\|\boldsymbol{\beta}\|^2,
  \label{eq:ridge_objective}
\end{equation}
where $\lambda$ is the ridge penalty and controls the strength of the regularisation.

The test statistic $Q_\lambda$ quantifies the improvement
in the description of the charge labels when allowing for
a phase-space-dependent asymmetry, relative to a model
with no local asymmetry ($\boldsymbol{\beta}=0$).
The reduction in the penalised objective is given by
\begin{equation}
  Q_\lambda = v^{\mathsf T}(G+\lambda N I)^{-1}v,
  \qquad
  v=\sum_{i=1}^{N}u_i\,g(x_i),
  \qquad
  G=\sum_{i=1}^{N}g(x_i)g(x_i)^{\mathsf T},
  \label{eq:qfull}
\end{equation}

In kernel form, this yields a regularised kernel Fisher statistic for testing
whether two samples are drawn from the same
distribution~\cite{Harchaoui:2007}. Under $H_0$, the charge labels are
exchangeable conditional on the phase-space coordinates of all candidates and
the two sample sizes. Permuting the labels while holding the basis
fixed therefore gives the exact conditional null distribution of
$Q_\lambda$.

When the relevant projections of the permuted labels are
approximately Gaussian, the null distribution of
$Q_\lambda/\sigma_u^2$, with $\sigma_u^2=N^{-1}\sum_i u_i^2$, is
approximated by $\sum_j\mu_j\chi^2_{1,j}$, where the $\chi^2_{1,j}$
are independent and $\mu_j=d_j/(d_j+\lambda N)$ for the nonzero
eigenvalues $d_j$ of $G$. Section~\ref{sec:tail} compares tail
probabilities obtained using the Lugannani--Rice saddlepoint
approximation~\cite{Lugannani:1980} with those obtained from label
permutations.

The test $z_{\rm full}$ is constructed from the sum of
$Q_{b\lambda}/\sigma_{b\lambda}$ over the bases $b$ and nine penalty
values between $10^{-4}$ and $1$, where $\sigma_{b\lambda}$ is the
null standard deviation of $Q_{b\lambda}$. The terms in this sum are
correlated because they use the same charge labels. Under permutation
calibration, the same label permutation is applied to all terms.
Three bases are used on the Dalitz plot:
\begin{itemize}
  \item \textbf{Tangent features.} A network with three hidden layers
    of 64 units is trained to distinguish the charge-summed sample
    from events generated uniformly in phase space. Its output logit
    is linear in the final-layer activations $h(x)$. The centred
    activations $h(x)-\mathbb{E}_{\hat p}[h]$ are the score functions
    at $w=0$ of the exponential family
    $p_w(x)\propto\hat p(x)\exp[w^{\mathsf T}h(x)]$, where $\hat p$
    is the learnt density. They describe infinitesimal deformations
    of $\hat p$. Activations from the earlier layers provide
    additional basis functions.
  \item \textbf{Tangent features with empirical-CDF inputs.}
    The same network architecture is used, with the empirical
    cumulative distribution function of each coordinate evaluated
    at the event and supplied as an additional input. These inputs
    expand densely populated intervals on the transformed scale.
  \item \textbf{Spline and angular basis.} Cubic B-splines in each
    invariant mass are multiplied by Legendre polynomials of degree
    up to $\ell=2$ in the helicity-angle cosine of the corresponding
    particle pair.
\end{itemize}
Both density networks are trained on the charge-summed sample. The
bases, knots and penalties were fixed before the reported results
were computed. The time-reversal closure described below was
introduced after inspecting the four-body results obtained with the
original basis (Section~\ref{sec:kpimumu}).

\paragraph{Relation to the classifier tests.}

For a fixed value of $\lambda$, $Q_\lambda$ measures the
improvement obtained from a supervised fit of the charge labels:
a ridge regression that is linear in the supplied representation
$g(x)$, but potentially non-linear in the original phase-space
coordinates. In the construction of $z_{\rm full}$, two of the
three representations are learnt by neural networks, while the
third is a fixed expansion in B-splines and Legendre polynomials.

The two approaches therefore share the underlying idea of
learning a phase-space-dependent asymmetry, but differ in how
the charge information is used. In the split-sample approach,
the classifiers use the charge labels of the training events
to learn an asymmetry function, which is subsequently evaluated
on independent events. In the full-sample approach, the
representations are constructed without using the charge labels.
The charge information enters only through the subsequent
ridge regression, and all events contribute to both the
estimation of the asymmetry and the construction of the
test statistic.

The trade-off is that, while the split-sample approach uses
the training events to identify a specific asymmetry pattern,
the quadratic test probes multiple possible patterns within
the span of the basis functions. Statistical fluctuations
along these directions contribute to the null distribution,
with their contributions controlled by the weights $\mu_j$.
The statistics obtained for different values of the
regularisation parameter are combined according to a
prescribed procedure, rather than selecting the value that
gives the largest observed significance.

\paragraph{Closure under naive time reversal.}
For each feature $h(x)$, the basis can be augmented with its transform
$h(\mathcal{T}x)$ under naive time reversal. For the four-body decay
studied here, $\mathcal{T}$ acts on the angle between the decay planes
as $\phi\to2\pi-\phi$. The augmented basis spans the even and odd
components of each original feature under this transformation. This
distinction is relevant because a T-odd \CP{} asymmetry can arise
without a strong-phase difference.

For a three-body decay of spinless particles, the closure leaves the
basis unchanged. For the four-body decay studied here, it doubles
the number of supplied tangent features. In the benchmarks of
Section~\ref{sec:kpimumu}, the closure improves sensitivity to T-odd
asymmetries and reduces sensitivity to T-even asymmetries by a few
per cent. Its use can therefore be guided by the expected symmetry
of the CPV nature under naive time reversal.

\paragraph{Combining test statistics.}
Two test statistics evaluated on the same sample can be correlated
under $H_0$. For standardised statistics $z_1$ and $z_2$, the
correlation-adjusted Stouffer combination is
\begin{equation}
  z_{\rm comb}=\frac{z_1+z_2}{\sqrt{2+2r}},
\end{equation}
where $r$ is their null correlation. It is estimated from
\CP{}-symmetric pseudo-experiments or from label permutations that
reproduce the full testing procedure. The combined statistic is
approximately standard normal in the bulk of the null distribution.
Its far tail is examined separately in Section~\ref{sec:tail}.
The Bonferroni combination,
$p_{\rm comb}=\min\{1,\,2\min(p_1,p_2)\}$, gives a valid combined
$p$-value for any dependence between the component tests, provided
that $p_1$ and $p_2$ are individually valid.

\subsection{Information from an amplitude model}
\label{sec:amp_method}

An amplitude model for the charge-summed sample can provide basis
functions motivated by the decay dynamics. Let
$\bar{\mathcal A}(x)=\sum_{j=1}^{n_c}c_jF_j(x)$ be the reference
isobar amplitude, where $F_j(x)$ denotes the amplitude function of
component $j$. For small \CP{}-violating changes in the complex
coefficients $c_j$, the local asymmetry is, up to a phase-space-independent
normalisation term, a linear combination of the $2n_c$ functions
\begin{equation}
  \Famp =
  \left\{
    \frac{\operatorname{Re}(F_j\bar{\mathcal A}^{*})}{m},
    \frac{\operatorname{Im}(F_j\bar{\mathcal A}^{*})}{m}
  \right\}_{j=1}^{n_c},
\end{equation}
where $m$ is the \CP{}-averaged phase-space density
(Appendix~\ref{app:features}). After centring, these functions are
used as the basis in Eq.~(\ref{eq:qfull}) to construct the test
$z_{\rm amp}$. The same conditional permutation procedure applies
when the amplitude basis is constructed without using the charge
labels. The power depends on how well the basis represents the
true asymmetry.

\subsection{Interpretation in phase space}
\label{sec:interpretation_method}

Maps of $\Ahat(x)$ show the estimated sign and spatial pattern of
the local asymmetry across phase space. For out-of-fold predictions,
each event is scored by a model fitted without that event. The maps
are descriptive and do not assign local significances to the
features they reveal. A region identified from such a map can be
tested on an independent sample, for example by applying the
linear statistic to events in that region with the region and score
fixed before the independent test labels are examined.
\section{Simulated samples}
\label{sec:samples}

The tests are evaluated using simulated samples of two decay modes.
The three-body decay $\Dp\to K^-K^+\pi^+$ provides a two-dimensional
Dalitz plot, for which we adopt the physics-motivated binning scheme
used in Ref.~\cite{LHCb2024DKKpi}. The four-body decay $B^0\to K^+\pi^-\mu^+\mu^-$ provides a benchmark in a
five-dimensional phase space. The injected \CP{}-violation scenarios
are chosen to probe the sensitivity of the tests to different
asymmetry patterns. The baseline samples are generated without
background or detector effects. The effects of these contributions
are left for future work.

\subsection{\texorpdfstring{$\Dp\to K^-K^+\pi^+$}{D+ -> K- K+ pi+}}
\label{sec:generation}

\begin{figure}[tbp]
  \centering
  \includegraphics[width=0.95\textwidth]{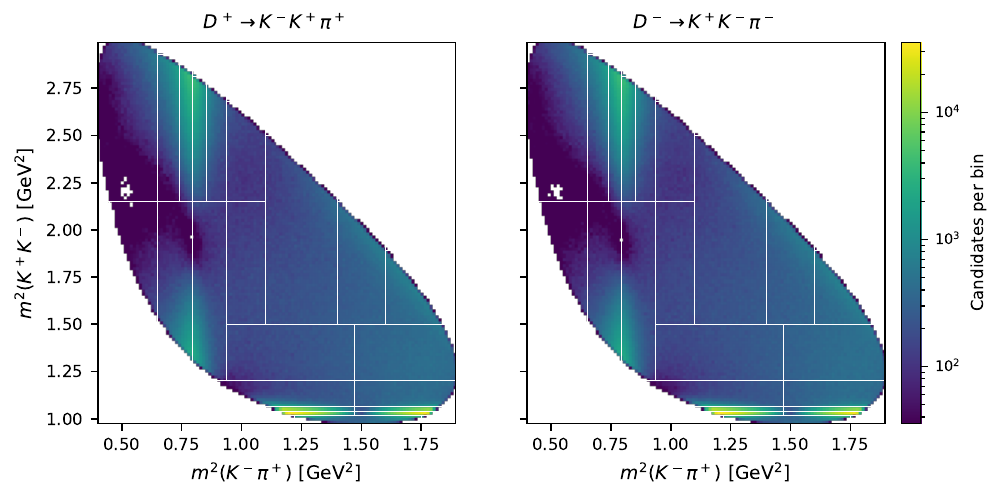}
  \caption{Dalitz distributions for $\Dp$ (left) and $\Dm$ (right)
    in an illustrative sample of $6.4\times10^6$ decays generated
    outside the benchmark grid, with an injected phase difference
    of $2.5^\circ$ between the $\Dp$ and $\Dm$ coefficients of the
    $\phi(1020)$ component. The two panels share a colour scale.
    The rectangles indicate the physics-motivated binning used
    for the binned test~\cite{LHCb:2011ab}.}
  \label{fig:dalitz}
\end{figure}

Pseudo-experiments for $\Dp\to K^-K^+\pi^+$ and its charge-conjugate
decay are generated with \textsc{Laura++}~\cite{Back:2017zqt}. The
Dalitz-plot coordinates are $m^2_{23}=m^2(K^+K^-)$ and
$m^2_{13}=m^2(K^-\pi^+)$ for $\Dp$, with the corresponding
charge-conjugate invariants used for $\Dm$. The decay amplitude for
each charge is modelled as a coherent sum of seven isobar components.
The corresponding probability densities with respect to the
phase-space measure $\mathrm{d}\Phi$ are
\begin{equation}
  \mathcal{A}_\pm(x)=\sum_{j=1}^{7}c_j^\pm F_j(x),
  \qquad
  p_\pm(x)=
  \frac{|\mathcal{A}_\pm(x)|^2}
       {\displaystyle\int|\mathcal{A}_\pm(x')|^2\,\mathrm{d}\Phi(x')}.
\end{equation}
Here $c_j^\pm$ are the complex isobar coefficients for the two
charges, and $F_j(x)$ are the component amplitudes shared by both
charges. The resonant terms use relativistic Breit--Wigner
lineshapes, Blatt--Weisskopf barrier factors and Zemach angular
functions. Each component amplitude is normalised such that
$\int |F_j(x)|^2\,\mathrm{d}\Phi(x)=1$. The model is based on the
components considered by CLEO-c~\cite{CLEO:2008msk}, with the
components used for generation listed in Table~\ref{tab:model}.
Figure~\ref{fig:dalitz} shows the Dalitz distributions for an
illustrative benchmark.

\begin{table}[tbp]
  \centering
  \caption{Isobar model used to generate the
    $\Dp\to K^-K^+\pi^+$ samples. The resonance masses and widths
    are set to the \textsc{Laura++} defaults. The phases
    $\arg c_j^+$ and fit fractions (FF) are given for the $\Dp$
    model.}
  \label{tab:model}
  \small
  \begin{tabular}{llcccccc}
\toprule
Component & Channel & $J$ & $m_0$ [GeV] & $\Gamma_0$ [GeV] & $|c_j|$ & $\arg c^+_j$ [deg] & FF [\%]\\
\midrule
$\phi(1020)$ & $K^+K^-$ & 1 & 1.0195 & 0.0042 & 1.040 & $-163$ & 34.9\\
$a_0(1450)^0$ & $K^+K^-$ & 0 & 1.474 & 0.265 & 0.423 & $116$ & 5.8\\
$\phi(1680)$ & $K^+K^-$ & 1 & 1.680 & 0.150 & 0.141 & $-112$ & 0.6\\
$K^*(892)^0$ & $K^-\pi^+$ & 1 & 0.8956 & 0.0473 & 1 & $0$ & 32.3\\
$K^*_0(1430)^0$ & $K^-\pi^+$ & 0 & 1.425 & 0.270 & 0.855 & $70$ & 23.6\\
$\kappa(800)^0$ & $K^-\pi^+$ & 0 & 0.824 & 0.478 & 0.522 & $-87$ & 8.8\\
$K^*_2(1430)^0$ & $K^-\pi^+$ & 2 & 1.4324 & 0.109 & 0.257 & $171$ & 2.1\\
\bottomrule
\end{tabular}

\end{table}

\paragraph{\CP{}-violating scenarios.}
Each scenario modifies a single isobar coefficient. A phase difference
is introduced through $\arg c^-_j=\arg c^+_j+\Delta\phi$, or a relative
magnitude difference through $|c^-_j|=|c^+_j|(1+\delta)$. The magnitude
is held fixed for phase variations, and the phase is held fixed for
magnitude variations. All other coefficients are common to the two
charges. Five components are varied independently: the narrow
$\phi(1020)$ resonance, around which part of the physics-motivated
binning is designed, the $K^*(892)^0$ vector resonance, whose band
crosses the $\phi(1020)$ band, the broad scalar components
$a_0(1450)^0$ and $\kappa(800)^0$, and the small tensor component
$K^*_2(1430)^0$, whose band is not aligned with the bin boundaries.

For each component and each type of variation, two effect sizes are
chosen to give target oracle significances of $\zor=5$ and $10$,
yielding 20 scenarios (Table~\ref{tab:scenarios}). The corresponding
asymmetry maps for $\zor=10$ are shown in Appendix~\ref{app:asym_maps}.
Each scenario is
generated at three sample sizes, $N=10^5$, $4\times10^5$ and
$1.6\times10^6$ decays summed over both charges, with
\shNperCell{} pseudo-experiments per configuration. To keep the
target oracle significance fixed, the injected phase or magnitude
difference is reduced approximately as $N^{-1/2}$.

Null samples are generated with $c_j^+=c_j^-$ for all components
(\shNnull{} pseudo-experiments in total). Additional null samples
are constructed by pairing independent samples of the same charge
from different pseudo-experiments within a given configuration.
The two samples in each such pair are drawn from the same
phase-space distribution. The generated $\Dp$ and $\Dm$ yields
reflect the integrated rates of their respective amplitude models.
The tests account for the overall yield difference using the
observed charge counts and probe the dependence of the asymmetry
on the phase-space coordinates. Studies using a subset of the
samples are identified where their results are presented.

The generator-level densities are used to evaluate the true
log-density ratio $\ell(x)$ and the corresponding local asymmetry
$\Acp(x)$ for each event. These quantities define the oracle test
and allow the efficiency measure $\rho$ in Eq.~(\ref{eq:rho}) to be
evaluated. In samples with large local asymmetries, for which
$|\Acp|$ can approach unity, the observed charge asymmetry in
quantile bins of $\Acp$ is described by
$\tanh[(a\ell+c)/2]$. The fitted slopes $a$ range from
$\sFtCalSlopeMin$ to $\sFtCalSlopeMax$.

\begin{table}[tbp]
  \centering
  \caption{Injected phase differences $\Delta\phi$ and relative
    magnitude differences $\delta$ for the five isobar components.
    Values are given for target oracle significances of $\zor=5$
    and $10$ at $N=1.6\times10^6$ decays. At the other sample sizes,
    the injected differences scale approximately as $N^{-1/2}$.}
  \label{tab:scenarios}
  \small
\begin{tabular}{llcc}
\toprule
Component & Type & \multicolumn{2}{c}{$N=1.6\times10^6$}\\
\cmidrule(lr){3-4}
 & & $\zor=5$ & $\zor=10$\\
\midrule
$\phi(1020)$ & $\Delta\phi$ [deg] & 1.20 & 2.41\\
 & $\delta$ [\%] & 0.85 & 1.71\\
$K^*(892)^0$ & $\Delta\phi$ [deg] & 1.06 & 2.13\\
 & $\delta$ [\%] & 0.90 & 1.81\\
$a_0(1450)^0$ & $\Delta\phi$ [deg] & 1.23 & 2.45\\
 & $\delta$ [\%] & 2.99 & 5.98\\
$\kappa(800)^0$ & $\Delta\phi$ [deg] & 1.42 & 2.85\\
 & $\delta$ [\%] & 1.85 & 3.70\\
$K^*_2(1430)^0$ & $\Delta\phi$ [deg] & 1.92 & 3.83\\
 & $\delta$ [\%] & 4.79 & 9.56\\
\bottomrule
\end{tabular}

\end{table}

\paragraph{Reference methods.}
The binned test uses the physics-motivated binning of
Ref.~\cite{LHCb:2011ab}, which follows the expected asymmetry pattern for CP violation introduced as a phase difference in the $\phi(1020)$ or
$K^*(892)^0$ bands (Figure~\ref{fig:dalitz}). Bins containing
fewer than ten candidates are excluded, not being considered for the $\Scp$ calculation. The Energy Test is applied
to the Dalitz-plot coordinates using fixed Gaussian kernel widths
in the range $0.05$--$0.5\,\mathrm{GeV}^2$.

\subsection{\texorpdfstring{$B^0\to K^+\pi^-\mu^+\mu^-$}{B0 -> K+ pi- mu+ mu-}}
\label{sec:kpimumu_sample}

The four-body phase space is parametrised by the squared dilepton invariant mass $q^2$, the squared hadronic invariant mass $m^2_{K\pi}$, and three decay angles
$\Omega=(\cos\theta_K,\cos\theta_\ell, \phi)$. The definition of these variables and the adopted angular
conventions are given in Appendix~\ref{app:kinematics}. The simulated sample
contains $1.02\times10^6$ decays in the ranges
$q^2=0.1$--$0.98\,\mathrm{GeV}^2$ and
$m_{K\pi}=1.0$--$1.835\,\mathrm{GeV}$. The benchmark includes
\CP{} violation induced by a complex new-physics contribution to
the Wilson coefficient, $C_9^{\rm NP}=-0.8+1.2i$, and has an
integrated rate asymmetry of $2.5\%$. Projections of the local
asymmetry are shown in Figure~\ref{fig:asym_kpimumu}.

The sample is divided into 384 pseudo-experiments of approximately
2650 decays each, arranged in four groups. Test samples are formed
by pooling $k=1,2,4$ or $16$ pseudo-experiments from a single group.
The corresponding sample sizes are approximately
$\sTenNOne\times10^3$, $\sTenNTwo\times10^3$,
$\sTenNFour\times10^3$ and $\sTenNSixteen\times10^3$ decays, with
$\sTenSOne$, $\sTenSTwo$, $\sTenSFour$ and $\sTenSSixteen$ test
samples, respectively. A null counterpart is constructed for each
test sample by permuting its charge labels at fixed phase-space
coordinates and charge counts, yielding $\sTenNnull$ null samples.
Any step that depends on the test-sample labels is evaluated
using the permuted labels.

An independently trained BDT provides a reference for the attainable
significance. The BDT uses depth-three trees with $q^2$, $m^2_{K\pi}$
and the angular functions defined below as inputs. For each test
sample, it is trained on the approximately $7.6\times10^5$ decays
in the other three groups. The resulting significance,
$z_{\rm ref}$, is used as the denominator of the reported relative
efficiencies. Since the expected oracle significance is at least
as large as that of the reference classifier in the local-asymmetry
limit, these ratios can overestimate the corresponding efficiencies
relative to the oracle.

\paragraph{Angular moments.}
The angular-moment test compares the coefficients of the particle
and antiparticle angular distributions. The basis functions are
\begin{equation}
  f_{l_K l_\ell m}^{c,s}(\theta_K,\theta_\ell,\phi)
  =
  P_{l_K}^{m}(\cos\theta_K)\,
  P_{l_\ell}^{m}(\cos\theta_\ell)
  \begin{cases}
    \cos(m\phi), & c,\\
    \sin(m\phi), & s,
  \end{cases}
  \qquad
  \begin{gathered}
    0\leq l_K\leq4,\quad 0\leq l_\ell\leq2,\\
    0\leq m\leq\min(l_K,l_\ell).
  \end{gathered}
  \label{eq:angbasis}
\end{equation}
Here $P_l^m$ are associated Legendre functions, and only the
cosine term is retained for $m=0$. The full basis has 36
nonconstant angular functions and spans the angular dependence
of the $S$, $P$ and $D$ waves of the $K\pi$ system.

The angular-moment test is constructed in six kinematic bins, defined
by a $q^2$ boundary at $0.54\,\mathrm{GeV}^2$ and $m_{K\pi}$
boundaries at $1.4$ and $1.6\,\mathrm{GeV}$. Including the relative
bin populations and removing one overall normalisation, the test
has an asymptotic $\chi^2$ distribution with
$p=6\times19-1=113$ degrees of freedom for the $S$- and $P$-wave
basis ($l_K\leq2$), and $p=6\times37-1=221$ when the $D$ wave is
included. The basis requires the spins of the contributing
$K\pi$ waves and is independent of the resonance lineshapes.
\section{Results}
\label{sec:results}

Unless otherwise specified, the results of this section were obtained using simulated samples of $\Dp\to K^-K^+\pi^+$ decays. The extension to higher-dimensional phase-spaces is subsequently investigated using simulation of $B^0\to K^+\pi^-\mu^+\mu^-$ decays in Section~\ref{sec:kpimumu}.

\subsection{Behaviour under the null hypothesis}
\label{sec:null_validation}

\begin{figure}[tbp]
  \centering
  \includegraphics[width=0.95\textwidth]{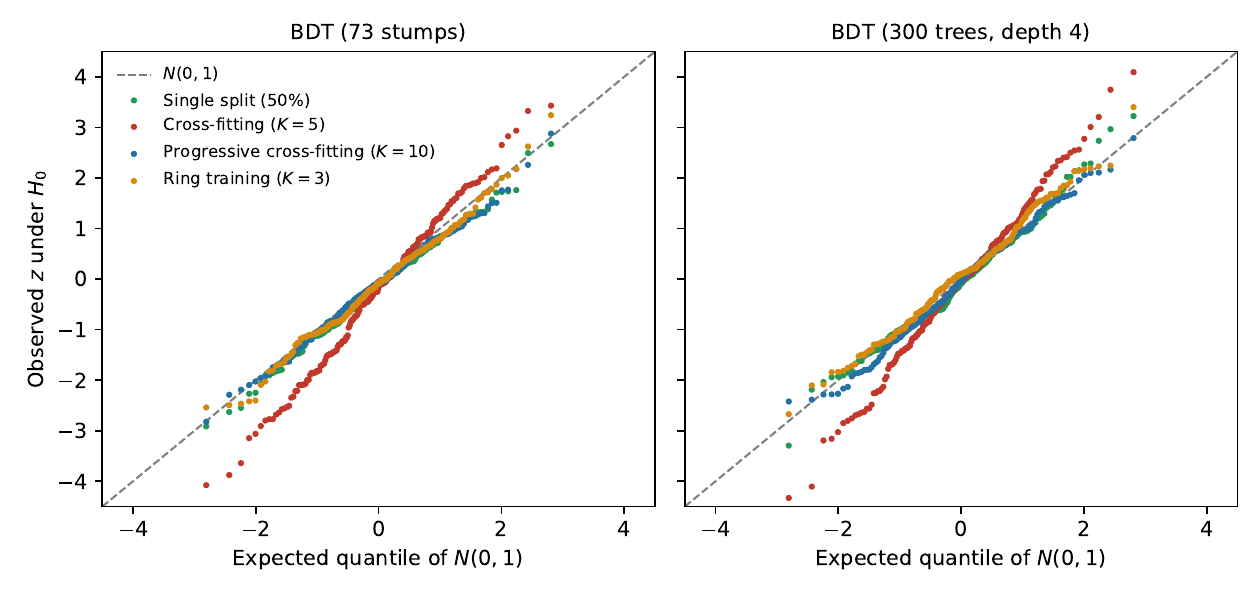}\\
  \includegraphics[width=0.6\textwidth]{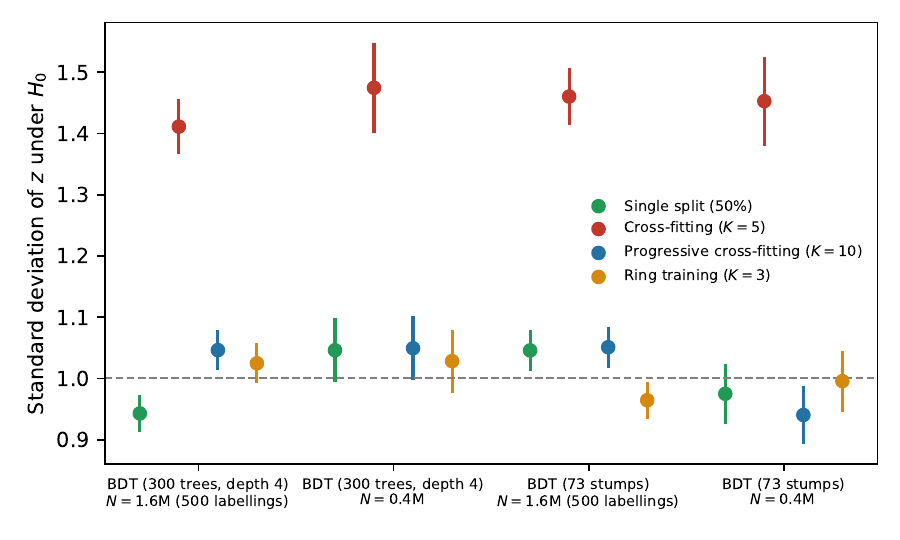}
  \caption{Null distributions of the BDT statistic $z$ for the
    four training schemes: a single split with half of the events
    used for training, cross-fitting with $K=5$, progressive
    cross-fitting with $K=10$ and ring training with $K=3$. Two BDT
    configurations are shown, with 73 trees of depth one and 300
    trees of depth four. The upper panels compare the empirical
    quantiles of $z$ with those of a standard normal distribution
    for samples of $4\times10^5$ events. The lower panel shows the
    null standard deviation of $z$ and its statistical uncertainty
    at both sample sizes. At $1.6\times10^6$ events it is computed
    from \sOnePermNlabel{} samples: each of the \sOneNnulls{} null
    pairs is relabelled ten times by permuting the class labels,
    with new folds and every model retrained.}
  \label{fig:s1_null}
\end{figure}

\paragraph{Training schemes.}
Exact null samples are constructed by pairing candidates of the same
charge from two independent pseudo-experiments and labelling each
candidate by its pseudo-experiment of origin. The two classes thus
have identical phase-space distributions. The four BDT training
schemes of Section~\ref{sec:classifier} are evaluated on
\sOneNnulls{} such pairs, each containing $1.6\times10^6$ events.
Each pair is also divided into four subsamples of $4\times10^5$
events. At $1.6\times10^6$ events, each pair is in addition
relabelled ten times by permuting the class labels, with new folds
and every model retrained, which gives \sOnePermNlabel{} null
samples (Figure~\ref{fig:s1_null}).

At $4\times10^5$ events, ordinary cross-fitting gives a null
standard deviation of
$\sOnexgbtThreeNFourcrossfitFivesd\pm
\sOnexgbtThreeNFourcrossfitFivesderr$
and a rejection rate of $\sOnexgbtThreeNFourcrossfitFivesize\%$
for a one-sided test at the nominal $5\%$ significance level
($z > 1.645$). At $1.6\times10^6$ events the corresponding values
are
$\sOnexgbtThreePermcrossfitFivesd\pm
\sOnexgbtThreePermcrossfitFivesderr$
and $\sOnexgbtThreePermcrossfitFivesize\%$. The single-split,
progressive cross-fitting and ring-training schemes give standard
deviations within two standard errors of unity at both sample
sizes. Across the \shNnull{} independently
generated \CP{}-symmetric pseudo-experiments at the three sample
sizes, the null standard deviations of the statistics in
Table~\ref{tab:eff_scen} range from $0.96$ to $1.03$.

\paragraph{Normal approximation with fixed scores.}
For scores constructed independently of the test labels, the
fixed-score permutation distribution gives the exact conditional
null distribution of $z$. The normal approximation is compared
with a reference distribution obtained from \sTwoNref{}
permutations. Over the configurations examined, with
$10^3\leq N\leq4\times10^5$ and $\Dm$ fractions as low as $0.1$,
the absolute skewness of $z$ is at most \sTwoClfSkewMax{}.
The upper-tail $p$-values from the normal approximation agree with
those from permutations within Monte Carlo precision up to $z=3.5$.
A generalised Pareto fit~\cite{pickands1975extreme,knijnenburg2009pareto} to the tail of a few thousand permutations
underestimates the reference $p$-value by a factor
\sTwoGpdZThreeFive{} at $z=3.5$. The reported results use the
calibrations described below.

\paragraph{The far tail.}
\label{sec:tail}
Direct estimates of rejection probabilities beyond $3\sigma$
require more draws than are available from the independently
generated pseudo-experiments alone. The tail study therefore uses
\sTwNperm{} label permutations of \sTwNpermExpt{} null
pseudo-experiments at $N=10^5$. For tests that use the labels in
training, the folds are redrawn and the learners are refitted for
each permutation. This reproduces the full training and evaluation
procedure under the null.

The numbers of permutations exceeding each threshold (exceedance
counts) for $z_{\rm full}$, the BDT with
progressive cross-fitting and \ScpPhys{} are compatible with the
standard normal expectation through the $4\sigma$ threshold
(Table~\ref{tab:tail}). For the Stouffer combinations, the
exceedance rates are \sTwStoufRatioThree{} times the standard
normal expectation at $3\sigma$ and approximately
\sTwStoufRatioFour{} times at $4\sigma$. This excess indicates that
the correlation adjustment alone does not capture the joint
upper-tail behaviour of the component statistics. In a
separate set of \sTwNzs{} permutations of \sTwZsNexpt{} null
pseudo-experiments at $N=10^5$, with the folds redrawn and the
learners refitted, the BDT and the MLP with ring training have
skewness \sTwRingBdtSkew{} and \sTwRingMlpSkew{} and exceed
$3\sigma$ \sTwRingBdtGtThree{} and \sTwRingMlpGtThree{} times,
compared with \sTwZsExpThree{} expected. This is consistent with
dependence among the contributions of folds linked by the
training cycle.

For $z_{\rm full}$ and \ScpPhys{}, the basis and binning are held fixed
across permutations, allowing the required sums to be evaluated
in batches by matrix multiplication. In \sTwVHkNdraws{}
permutations at $N=10^5$, $z_{\rm full}$ exceeds $4\sigma$
\sTwVHkFullGtFour{} times, compared with \sTwVHkExpFour{} expected
under the standard normal approximation. At $5\sigma$, the
corresponding counts are \sTwVHkFullGtFive{} and
\sTwVHkExpFive{}. At $3\sigma$, the observed count is $2.3\%$
above the nominal expectation, with a spread of $\pm0.5\%$
across event sets. This excess corresponds to a shift of $0.008$
on the $z$ scale.

\begin{table}[tbp]
  \centering
  \caption{Skewness and upper-tail exceedance counts for
    \sTwNperm{} label permutations of \sTwNpermExpt{} null
    pseudo-experiments at $N=10^5$. For the BDT tests, the folds
    are redrawn and the classifiers are refitted for each
    permutation. The expected counts are calculated under a
    standard normal null and are shown with central $95\%$
    Poisson reference intervals.}
  \label{tab:tail}
  \small
  \begin{tabular}{lrrrr}
\toprule
 & skewness & $>3\sigma$ & $>3.5\sigma$ & $>4\sigma$\\
\midrule
expected & 0 & 135.0 [113,158] & 23.3 [14,33] & 3.2 [0,7]\\
$z_{\rm full}$ & $0.00$ & 135 & 23 & 4\\
BDT (progressive) & $0.00$ & 149 & 25 & 1\\
\ScpPhys & $0.00$ & 131 & 31 & 3\\
BDT$\oplus$\ScpPhys & $0.08$ & 192 & 41 & 9\\
$z_{\rm full}\oplus$BDT$\oplus$\ScpPhys & $0.10$ & 187 & 48 & 10\\
\bottomrule
\end{tabular}

\end{table}

\subsection{Response to injected \CP{} violation}
\label{sec:cpv_response}

\begin{figure}[tbp]
  \centering
  \includegraphics[width=0.7\textwidth]{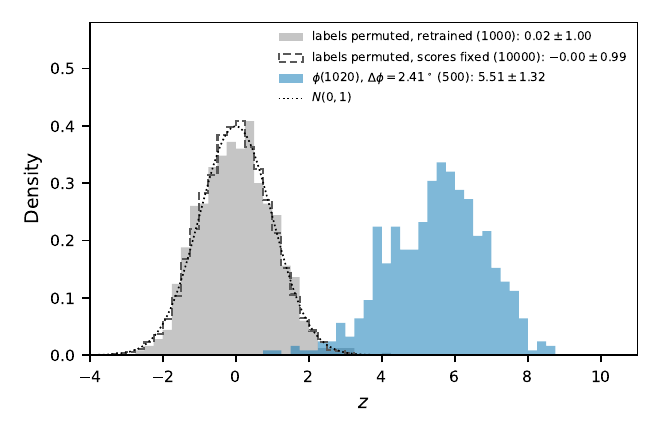}
  \caption{Distribution of the BDT significance $z$ ($\Fstd$, ring
    training with $K=3$) over 500 pseudo-experiments of
    $1.6\times10^6$ decays with an injected $\phi(1020)$ phase
    difference of $\Delta\phi=2.41^\circ$ (blue). The null
    distributions are obtained from the same pseudo-experiments by
    permuting the charge labels, either with the BDT retrained on
    each permutation (two per pseudo-experiment, filled grey) or
    with the scores held fixed (20 per pseudo-experiment, dashed).
    The legend gives the number of values and their mean and
    standard deviation. The dotted line shows the standard normal
    density.}
  \label{fig:s8_response}
\end{figure}

Figure~\ref{fig:s8_response} shows the distribution of the BDT
significance $z$, using $\Fstd$ and ring training with $K=3$, over
500 independent pseudo-experiments of $1.6\times10^6$ decays, compared to the null distribution. Each pseudo-experiment
has an injected phase difference of $\Delta\phi=2.41^\circ$ in the
$\phi(1020)$ component, corresponding to $\zor=10$. These
pseudo-experiments were generated for this comparison and are not
part of the ensemble used in Section~\ref{sec:power}. The null
distribution is obtained from the same pseudo-experiments in two
ways. In the first, the charge labels are permuted and the BDT is
retrained on each permuted sample, with two permutations per
pseudo-experiment. This reproduces the full training and evaluation
procedure under the null hypothesis. In the second, the labels are
permuted with the learnt scores held fixed, with 20 permutations per
pseudo-experiment.

The two null distributions agree with each other and with the
standard normal distribution. Their means and standard deviations
are $0.02\pm1.00$ with retraining and $0.00\pm0.99$ with fixed
scores, and a Kolmogorov--Smirnov test between them gives a
$p$-value of $0.80$. At this sample size, retraining does not widen
the null distribution. The \CP{}-violating pseudo-experiments give
a mean significance of $5.51$ with a standard deviation of $1.32$.
Of these, $96\%$ exceed $3\sigma$ and $67\%$ exceed $5\sigma$. The
spread is larger than under the null because it also includes the
fluctuation of the injected effect between pseudo-experiments. The
upper tail of the null distribution with ring training is examined
in Section~\ref{sec:tail}.

\subsection{Sensitivity without an amplitude model}
\label{sec:power}

All tests are evaluated on a common ensemble comprising
\shNcpv{} \CP{}-violating pseudo-experiments across the 20 scenarios
and three sample sizes, together with \shNnull{} \CP{}-symmetric
pseudo-experiments. The BDT and MLP use ring training with $K=3$.
Table~\ref{tab:eff_scen} summarises the efficiency by configuration,
and Table~\ref{tab:eff_n} shows its dependence on the sample size
$N$ and the target oracle significance $\zor$.

\begin{table}[tbp]
  \centering
  \caption{Efficiency $\varepsilon=\langle z\rangle/\langle\zor\rangle$
    for each configuration, averaged over $\zor=5$ and $10$
    and $N=10^5$, $4\times10^5$ and $1.6\times10^6$. The standard
    deviation of $z$ is evaluated on the \shNnull{} \CP{}-symmetric
    pseudo-experiments. Physics $\Scp$ denotes $\Scp$ with the physics-motivated binning.
    ET denotes the Energy Test with $\delta=0.2\,\mathrm{GeV}^2$. The BDT uses $\Fstd$ and
    the MLP uses the Dalitz-plot coordinates. Both use ring training.
    For each configuration, the highest efficiency among the tests
    without an amplitude model is shown in bold. The statistic
    $z_{\rm amp}$ uses amplitude directions from the generation
    model (Section~\ref{sec:amp_results}).}
  \label{tab:eff_scen}
  \small
\begin{tabular}{llccccc|c}
\toprule
Component & Change & \ScpPhys & ET & BDT & MLP & $z_{\rm full}$ & $z_{\rm amp}$ \\
\midrule
$\phi(1020)$ & $\Delta\phi$ & \textbf{0.50} & 0.27 & 0.47 & 0.31 & 0.47 & 0.76 \\
 & $\delta$ & 0.67 & 0.79 & 0.76 & 0.68 & \textbf{0.83} & 0.80 \\
$K^*(892)^0$ & $\Delta\phi$ & 0.47 & 0.33 & 0.49 & 0.50 & \textbf{0.52} & 0.75 \\
 & $\delta$ & 0.62 & 0.77 & 0.68 & 0.71 & \textbf{0.79} & 0.81 \\
$a_0(1450)^0$ & $\Delta\phi$ & 0.51 & 0.43 & 0.52 & 0.60 & \textbf{0.64} & 0.79 \\
 & $\delta$ & 0.46 & 0.45 & 0.46 & 0.50 & \textbf{0.56} & 0.79 \\
$\kappa(800)^0$ & $\Delta\phi$ & 0.37 & 0.40 & 0.41 & 0.49 & \textbf{0.56} & 0.78 \\
 & $\delta$ & 0.54 & 0.27 & 0.46 & \textbf{0.54} & 0.53 & 0.79 \\
$K^*_2(1430)^0$ & $\Delta\phi$ & 0.37 & 0.36 & \textbf{0.57} & 0.53 & 0.51 & 0.80 \\
 & $\delta$ & 0.30 & 0.18 & \textbf{0.48} & 0.41 & 0.45 & 0.77 \\
\midrule
mean & & 0.48 & 0.43 & 0.53 & 0.53 & 0.59 & 0.78 \\
null s.d. & & 1.01 & 0.98 & 1.02 & 1.00 & 1.03 & 0.96 \\
\bottomrule
\end{tabular}

\end{table}

\begin{table}[tbp]
  \centering
  \caption{Efficiency of the tests in Table~\ref{tab:eff_scen}
    as a function of $N$ and $\zor$, averaged over the ten
    configurations.}
  \label{tab:eff_n}
  \small
\begin{tabular}{lcccccc}
\toprule
 & \multicolumn{2}{c}{$N=10^5$} & \multicolumn{2}{c}{$4\times10^5$} & \multicolumn{2}{c}{$1.6\times10^6$}\\
\cmidrule(lr){2-3}\cmidrule(lr){4-5}\cmidrule(lr){6-7}
 & $\zor=5$ & $10$ & $5$ & $10$ & $5$ & $10$\\
\midrule
\ScpPhys & 0.40 & 0.58 & 0.39 & 0.58 & 0.37 & 0.56 \\
ET & 0.40 & 0.47 & 0.39 & 0.47 & 0.35 & 0.46 \\
BDT & 0.45 & 0.65 & 0.43 & 0.63 & 0.39 & 0.63 \\
MLP & 0.43 & 0.64 & 0.41 & 0.65 & 0.40 & 0.63 \\
$z_{\rm full}$ & 0.54 & 0.66 & 0.53 & 0.66 & 0.48 & 0.65 \\
$z_{\rm amp}$ & 0.69 & 0.87 & 0.70 & 0.87 & 0.70 & 0.87 \\
\bottomrule
\end{tabular}

\end{table}

\paragraph{Classifier performance.}
The BDT and MLP attain the same mean efficiency,
$\varepsilon=\shEffBdt$. This is a factor $\shRatioBdt$ higher
than the efficiency of \ScpPhys{}
($\shEffScp$) and exceeds that of the Energy Test ($\shEffEt$).
Among the fixed Energy Test kernel widths studied, from $0.05$
to $0.5\,\mathrm{GeV}^2$, $\delta=0.2\,\mathrm{GeV}^2$ gives the
highest mean efficiency, within $0.002$ of the result at
$\delta=0.3\,\mathrm{GeV}^2$. The MLP exceeds the efficiency of
\ScpPhys{} in \shWinsMlp{} of the ten configurations, and the BDT
does so in \shWinsBdt{}.

The relative performance of the two classifiers depends on the
asymmetry pattern. The BDT is more efficient for a phase difference
in the narrow $\phi(1020)$ resonance, reaching $\shBdtPhiPhase$
compared with $\shMlpPhiPhase$ for the MLP. In this configuration,
the interference pattern changes sign across a band only a few
MeV wide. A tree can place a split near such a sign change when it
is resolved by an input feature. The MLP performs better for broad
scalar contributions, reaching $\shMlpKappaMag$ compared with
$\shBdtKappaMag$ for the BDT for a magnitude difference in the
$\kappa(800)^0$ component.

A separate input study uses ten pseudo-experiments per configuration
at $N=4\times10^5$ and $1.6\times10^6$, with different fold
assignments. At $\zor=10$, the BDT reaches
$\varepsilon=\sFiveEpsLzeroBdtZTen$ using the Dalitz-plot coordinates
alone and $\sFiveEpsLoneBdtZTen$ using $\Fstd$. The MLP reaches
$\sFiveEpsLzeroMlpZTen$ using the Dalitz-plot coordinates alone.
The null correlation between the two classifier test statistics
is \shRBdtMlp. Averaging the logits gives an efficiency of
$\sFivebAvgBdtMlpZTen$ at $\zor=10$ in the corresponding comparison,
against $\sFivebBdtZTen$ for the BDT and $\sFivebMlpLzeroBigZTen$
for the MLP.

With regularisation scaled to the training sample size, the
efficiencies in Table~\ref{tab:eff_n} vary by at most $0.06$ over
a factor of 16 in $N$ at fixed $\zor$. They increase when $\zor$
is raised from $5$ to $10$. For the classifiers, this pattern is
consistent with the dependence on the information available in
the training sample, quantified by $z_{\rm tr}^2$ in
Eq.~(\ref{eq:pcount}).

\begin{figure}[tbp]
  \centering
  \includegraphics[width=0.45\textwidth]{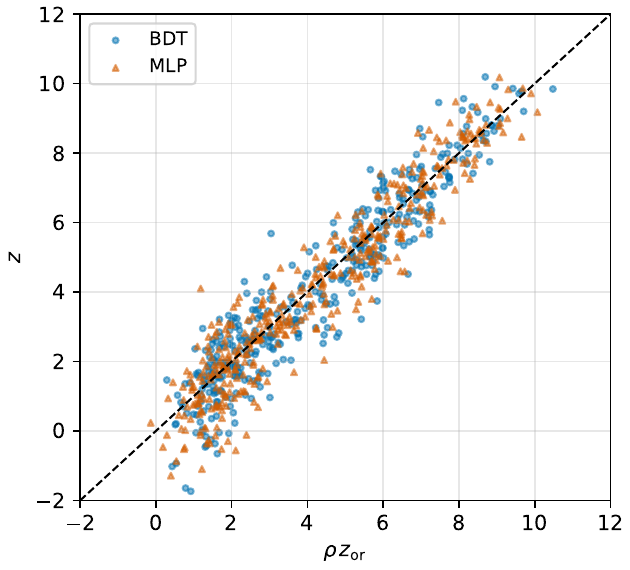}
  \caption{Observed test statistic $z$ for the BDT and MLP
    versus the prediction $\rho\,\zor$. Each point represents a
    \CP{}-violating pseudo-experiment with $\zor=5$ or $10$ and
    $N=4\times10^5$ or $1.6\times10^6$, evaluated with ring
    training. The dashed line indicates $z=\rho\,\zor$.}
  \label{fig:z_vs_rho}
\end{figure}

Figure~\ref{fig:z_vs_rho} compares the observed test statistic
$z$ with the prediction $\rho\,\zor$ from Eq.~(\ref{eq:rho}).
The correlation $\rho$ is evaluated between the learnt and true
local asymmetries on the tested events. The fitted slope is
$\shZrhoSlopeBdt$ for the BDT and $\shZrhoSlopeMlp$ for the MLP.

\paragraph{Quadratic test and combinations.}
The statistic $z_{\rm full}$ uses all events with basis functions
constructed without the charge labels. It attains a mean efficiency
of $\shEffFull$, a factor $\shRatioFull$ above that of \ScpPhys{},
and exceeds the efficiency of \ScpPhys{} in \shWinsFull{} of the ten
configurations. Its minimum efficiency across configurations,
$\shEffMinFull$, is higher than the corresponding minimum for
any other test without an amplitude model.

The Stouffer combination of the BDT and \ScpPhys{} attains a mean
efficiency of $\sNineEpsStouffer$. The Stouffer combinations have
heavier upper tails than a standard normal distribution
(Table~\ref{tab:tail}), so their rejection rates are compared
at a common false-positive rate. Using the empirical thresholds
from the permutations of Table~\ref{tab:tail} corresponding to a
one-sided $3\sigma$ false-positive rate, $z_{\rm full}$ rejects
$H_0$ in $\sTwPowFullThree$ of the \CP{}-violating
pseudo-experiments with $\zor=5$ and $10$. The corresponding
rejection fractions are $\sTwPowThreeThree$ for
$z_{\rm full}\oplus$BDT$\oplus$\ScpPhys, $\sTwPowStoufThree$ for
BDT${}\oplus{}$\ScpPhys, $\sTwPowBdtThree$ for the BDT with
progressive cross-fitting and $\sTwPowScpThree$ for \ScpPhys{}.
The gain from combining statistics is small at this calibrated
threshold.

\paragraph{Dependence on the physics-motivated binning.}
For a phase difference in the $\phi(1020)$ component, the
physics-motivated binning resolves the narrow interference pattern
and \ScpPhys{} attains the highest efficiency among the tests without
an amplitude model ($\shScpPhiPhase$, compared with
$\shFullPhiPhase$ for $z_{\rm full}$). For the $K^*_2(1430)^0$
component, the bin boundaries are less well aligned with the
asymmetry pattern and all tests based on learnt scores or bases
improve on \ScpPhys{}, with gains of up to a factor of $1.6$.

\subsection{Adding information from an amplitude model}
\label{sec:amp_results}

The quadratic test $z_{\rm amp}$, constructed from the 14 amplitude
directions of the generation model, attains a mean efficiency of
$\shEffAmp$ and a minimum efficiency of $\shEffMinAmp$ across the
configurations in Table~\ref{tab:eff_scen}. In these benchmarks,
the amplitude basis captures the leading asymmetry with relatively
few directions. The amplitude features also improve the classifier
performance. At $\zor=10$, the MLP trained on $\Famp$ reaches an
efficiency of $\sFivebMlpLfourBigZTen$.

The gain is sensitive to whether the amplitude model includes the
component in which \CP{} violation is injected. Omitting that
component reduces the efficiency of $z_{\rm amp}$ to
$\sThrRobOwnAmp$ at $\zor=10$ and $N=1.6\times10^6$, compared with
$\sThrRobOwnFull$ for $z_{\rm full}$. The moderate variations of
the coefficients and lineshapes considered here have a smaller
effect. The Bonferroni combination of $z_{\rm full}$ and
$z_{\rm amp}$ retains most of the gain with the full amplitude
model ($\varepsilon=\sThrEffBonf$) and limits the loss when the
affected component is omitted ($\varepsilon=\sThrRobOwnBonf$).

\subsection{Application to a four-body decay}
\label{sec:kpimumu}

The baseline classifier hyperparameters from the three-body study are carried over to the $B^0\to K^+\pi^-\mu^+\mu^-$ samples. The MLP uses the five phase-space coordinates, with $\phi$ represented by $(\cos\phi,\sin\phi)$. The BDT uses $q^2$, $m^2_{K\pi}$ and the
angular functions of Eq.~(\ref{eq:angbasis}). The basis used for $z_{\rm full}$ includes products of those angular functions with
cubic B-splines in $q^2$ and $m^2_{K\pi}$. It also includes tangent features from a density network trained on $6\times10^5$
charge-summed decays. For the basis with time-reversal closure,
the tangent features are evaluated at both $\phi$ and $2\pi-\phi$,
as described in Section~\ref{sec:frozen_method}. The Energy Test treats $\phi$ as periodic and scales the remaining coordinates to unit range, giving a dimensionless kernel width $\delta$.

In this benchmark, the injected asymmetry is concentrated in
angular terms that are odd under $\phi\to2\pi-\phi$
(Figure~\ref{fig:asym_kpimumu} in Appendix~\ref{app:asym_maps}). These include
terms proportional to $\sin 2\theta_K\sin 2\theta_\ell\sin\phi$
and $\sin 2\theta_K\sin\theta_\ell\sin\phi$, together with the
corresponding $S$--$P$ interference terms. The asymmetry also
changes sign across $m_{K\pi}$. The angular-moment test therefore
includes directions directly sensitive to the injected pattern.
Table~\ref{tab:s10} summarises the results. Across the
$\sTenNnull$ permuted samples, the null standard deviations
range from $\sTenNullSdMin$ to $\sTenNullSdMax$.

\paragraph{Classifier performance.}
The MLP using the phase-space coordinates attains
$\sTenRatioMlpMin$--$\sTenRatioMlpMax$ times the mean significance
of the angular-moment test. With the three-body hyperparameters,
the BDT attains at most $\sTenRatioXgbMax$ times the mean
significance of the moments. This configuration uses depth-one
trees with a minimum leaf occupancy of $20\%$ of the training
sample. Its logit is additive in the supplied features, so it
cannot form interactions between them through successive splits.
With depth-three trees selected on the other groups of
pseudo-experiments, the ratio reaches $\sFifXgbRatioMomTuned$
at $k=16$. Selecting the MLP hyperparameters in the same way
improves its mean significance by up to
$\sFifMlpGainSixteen\%$. These selections use simulations with
injected \CP{} violation. In this benchmark, selection by
out-of-fold log-loss on samples of a few thousand events favours
configurations with lower sensitivity to the injected asymmetry.

\paragraph{Quadratic test and time-reversal closure.}
With time-reversal closure, $z_{\rm full}$ attains $1.16$, $1.07$,
$1.09$ and $0.95$ times the mean significance of the angular-moment
test for $k=1$, $2$, $4$ and $16$, respectively. Without closure,
the corresponding ratios range from $\sTenRatioFullMin$ to
$\sTenRatioFullMax$. Adding the reflected features makes the odd
combinations $h(\phi)-h(2\pi-\phi)$ explicit in the span of the
basis and increases the mean significance by $18$--$22\%$.

\paragraph{Combinations and reference tests.}
The Stouffer combination of the MLP and the angular-moment test
attains $\sTenRatioMlpMomMin$--$\sTenRatioMlpMomMax$ times the
mean significance of the moments alone. At $k=4$, the fraction
of pseudo-experiments with $z>3$ increases from
$\sTenMomPthreeFour$ to $\sTenMlpMomPthreeFour$. The combination
of $z_{\rm full}$ and the MLP attains $1.12$--$1.32$ times the
mean significance of the moments, compared with $0.95$--$1.16$
for $z_{\rm full}$ alone. The gains in mean significance motivate
a comparison at matched false-positive rates, using the
upper-tail calibration discussed in Section~\ref{sec:tail}.

The Energy Test gives the lowest mean significance among the
methods considered. At the best fixed kernel width,
$\delta=0.1$, it attains $\sTenRatioEtMin$--$\sTenRatioEtMax$
times the mean significance of the angular-moment test. All
methods attain lower mean significances than the reference BDT,
which is trained on a sample 18 to 290 times larger than the
test samples. This comparison illustrates how the amount of
training data available to learn the asymmetry can affect the
attainable sensitivity.

\begin{table}[tbp]
  \centering
  \caption{Results for $B^0\to K^+\pi^-\mu^+\mu^-$. The table
    reports the mean significance of the reference classifier
    and the angular-moment test, the ratio of each test's mean
    significance to that of the angular-moment test, and the
    standard deviation of $z$ over the $\sTenNnull$ permuted
    samples. The number of pseudo-experiments per test sample
    is denoted by $k$, with $N\approx2650\,k$. ``Chosen on
    the decay'' denotes classifier settings selected by mean
    significance on the other three groups of pseudo-experiments.}
  \label{tab:s10}
  \small
\begin{tabular}{lccccc}
\toprule
$k$ & 1 & 2 & 4 & 16 & null s.d.\\
\midrule
reference classifier, $\langle z_{\rm ref}\rangle$ & 4.2 & 6.0 & 8.5 & 17.1 & 1.00\\
moments $S+P$, $\langle z\rangle/\langle z_{\rm ref}\rangle$ & 0.20 & 0.30 & 0.42 & 0.64 & 0.94\\
\midrule
\multicolumn{6}{l}{\emph{ratio of $\langle z\rangle$ to the moments test ($S+P$)}}\\
moments $S+P+D$ & 0.64 & 0.89 & 0.89 & 1.00 & 0.93\\
MLP on the five variables & 1.16 & 1.07 & 0.93 & 1.02 & 1.02\\
\quad settings chosen on the decay & 1.15 & 1.08 & 1.06 & 1.16 & \\
BDT of depth one & 0.06 & 0.16 & 0.19 & 0.30 & 0.96\\
\quad depth three, chosen on the decay & 0.45 & 0.50 & 0.62 & 0.81 & \\
$z_{\rm full}$ & 1.16 & 1.07 & 1.09 & 0.95 & 0.98\\
\quad without the closure under $\phi\to2\pi-\phi$ & 0.98 & 0.89 & 0.90 & 0.78 & 0.96\\
MLP $\oplus$ moments & 1.34 & 1.28 & 1.20 & 1.26 & 0.99\\
$z_{\rm full}\oplus$ MLP & 1.32 & 1.22 & 1.15 & 1.12 & \\
Energy Test, $\delta=0.1$ & 0.55 & 0.56 & 0.61 & 0.53 & 0.88\\
Energy Test, max.\ over $\delta$ & 0.44 & 0.44 & 0.51 & 0.42 & 0.91\\
\bottomrule
\end{tabular}

\end{table}

\subsection{Localisation of the asymmetry}
\label{sec:localisation}

The spatial resolution of an asymmetry map is limited by the number
of events in each cell. The maps are therefore constructed from two
samples of $6.4\times10^6$ decays each, generated by acceptance--rejection
from a large pool of \CP{}-conserving events. The injected effects are
those of the corresponding $\zor=10$ scenarios in
Table~\ref{tab:scenarios}, giving an oracle significance of approximately
$\shHsKtwoZor$ at the larger sample size.

Five estimators of $\Acp$ are compared. The BDT and MLP are each
evaluated with ring training ($K=3$) and progressive cross-fitting
($K=10$, with the first fold left unscored). The fifth estimator is the
score associated with the quadratic test. For a basis $b$, let $g_b$,
$G_b$ and $v_b$ denote the quantities defined in
Eq.~(\ref{eq:qfull}). The sum underlying $z_{\rm full}$ can be written as
\begin{equation}
  \sum_{b,\lambda}\frac{Q_{b\lambda}}{\sigma_{b\lambda}}
  = \sum_i u_i S(x_i),
  \qquad
  S(x)=\sum_{b,\lambda}
  \frac{g_b(x)^{\mathsf T}(G_b+\lambda N I)^{-1}v_b}
       {\sigma_{b\lambda}} .
  \label{eq:quadratic_map_score}
\end{equation}
The score $S(x)$ is itself fitted using the charge labels. For the
maps, its coefficients are fitted on one half of the sample and
evaluated on the other, with the roles of the halves then reversed.
Each event thus receives an out-of-sample score.

\paragraph{Calibration.}
The linear test statistic $z$ is invariant under a common positive
affine transformation of the scores. An asymmetry map also requires
a scale. Regularisation can shrink the estimated asymmetry by
different amounts across learners and across fits within a training
scheme. The scale of each fit is therefore estimated by regressing
the charge label on its score, with slope
\[
  \beta=\frac{\mathrm{Cov}(q,\Ahat)}{\mathrm{Var}(\Ahat)} .
\]
For equal charge fractions, $\mathbb{E}[q\mid x]=\Acp(x)$, so this
slope gives the linear projection of the centred true asymmetry onto
the centred score. The events scored by each fit are randomly divided
into two halves. The calibrated score $\beta(\Ahat-\overline{\Ahat})$
in each half uses the slope estimated in the other half. The same
procedure is applied to $S(x)$. In this way, the label of an event
does not enter the calibration of its own score.

\paragraph{Binning.}
For this simulation study, the map resolution is chosen using the
generator-level asymmetry. The finest uniform grid is selected for
which the statistical uncertainty on the charge asymmetry in a
typical cell is at most comparable to the spread of the true
asymmetry across cells. The resulting
$\shHsNbins\times\shHsNbins$ grid has approximately
$\shHsKtwoNcells$ populated cells, with a median of
$\shHsKtwoNmed\times10^3$ candidates per populated cell. The typical
statistical uncertainty is $\shHsKtwoErr$, compared with a spread
of $\shHsKtwoSd$ for the $K^*_2(1430)^0$ scenario and
$\shHsKappaSd$ for the $\kappa(800)^0$ scenario.

\begin{figure}[tbp]
  \centering
  \includegraphics[width=\textwidth]{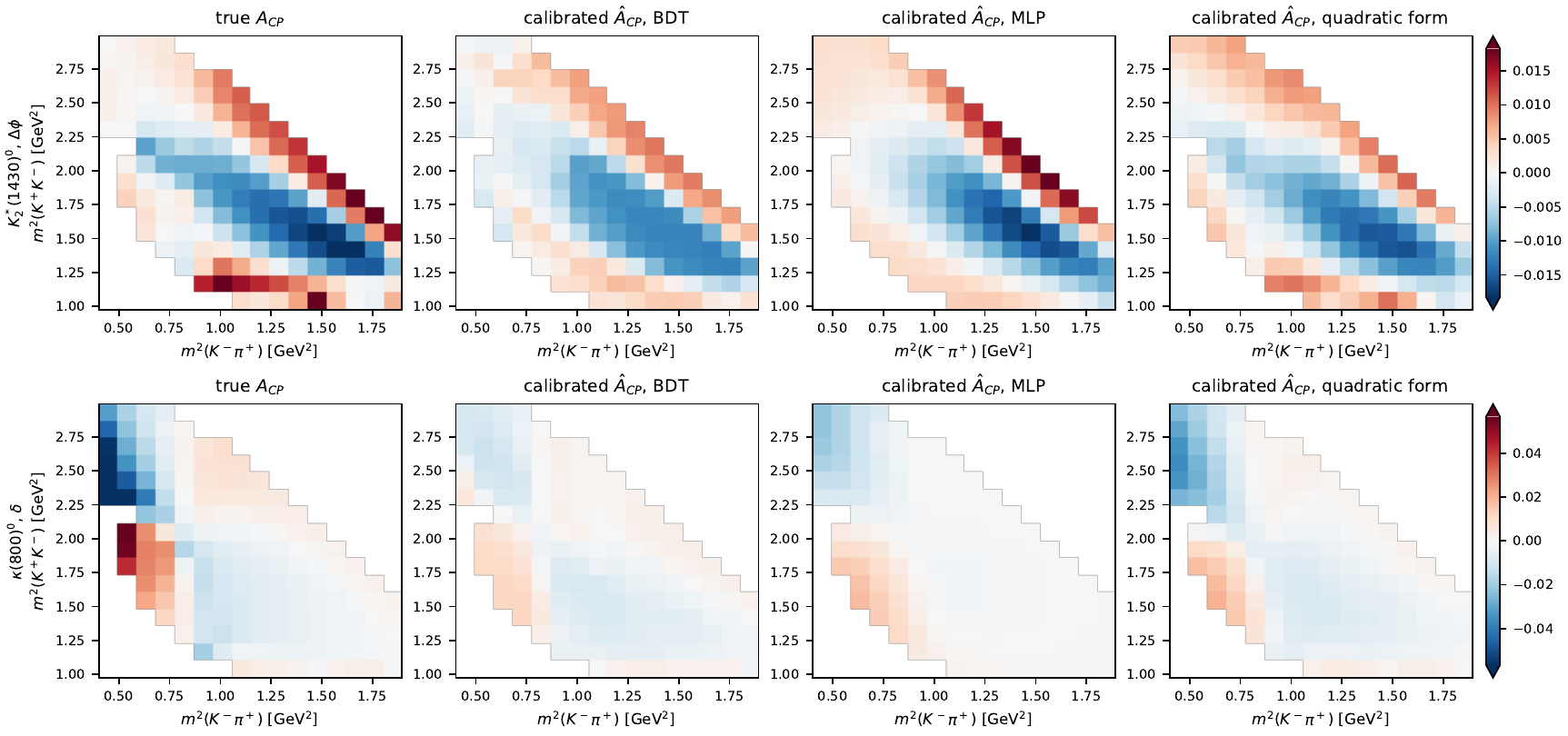}
  \caption{Generator-level local asymmetry and calibrated maps
    obtained with the ring-trained BDT and MLP and with the score
    associated with the quadratic test. The maps use a
    $\shHsNbins\times\shHsNbins$ Dalitz-plot grid and samples of
    $6.4\times10^6$ decays. The upper row shows a phase difference
    of $3.83^\circ$ in the $K^*_2(1430)^0$ component, and the lower
    row shows a relative magnitude difference of $3.7\%$ in the
    $\kappa(800)^0$ component. Each row uses a common symmetric
    colour scale with limits set by the 97th percentile of
    $|\Acp|$ across cells. Values beyond those limits are saturated.
    Cells with fewer than $\shHsMinCell$ candidates are left blank.}
  \label{fig:maps}
\end{figure}

\paragraph{Results.}
Table~\ref{tab:maps} and Figure~\ref{fig:maps} compare the learnt
and generator-level asymmetry maps. In the $K^*_2(1430)^0$
scenario, the asymmetry extends along bands that cross the Dalitz
plot. All five estimators recover its location and sign pattern,
with map correlations of $\rho_{\rm map}\simeq0.9$. The calibrated
maps also recover most of the spread of the true asymmetry across
cells.

In the $\kappa(800)^0$ scenario, the asymmetry is concentrated
in a narrow, sparsely populated strip at low $m^2(K^-\pi^+)$.
The classifiers give a smoother profile in this region, and
a linear rescaling cannot recover the local variation absent from
their scores. The score associated with the quadratic test resolves
the strip more clearly, with $\rho=\shHsKappaQuadRho$ and
$\rho_{\rm map}=\shHsKappaQuadRhoMap$. The corresponding map
correlations for the ring-trained BDT and MLP are
$\shHsKappaBdtRingRhoMap$ and $\shHsKappaMlpRingRhoMap$.
The quadratic estimator is fitted on half the sample per fit,
compared with one third for ring training, and its basis includes
B-splines with knots at quantiles of the invariant masses.

Progressive cross-fitting gives no consistent improvement in
localisation. For the MLP, the per-event correlations are
$\shHsKtwoMlpProgRho$ and $\shHsKappaMlpProgRho$ for the
$K^*_2(1430)^0$ and $\kappa(800)^0$ scenarios, respectively,
compared with $\shHsKtwoMlpRingRho$ and $\shHsKappaMlpRingRho$
with ring training. The early progressive fits use relatively
small training subsets, and averaging the scores within cells can
reduce the impact of event-level fluctuations. For example, the
progressive MLP reaches $\rho_{\rm map}=\shHsKappaMlpProgRhoMap$
in the $\kappa(800)^0$ scenario. These maps provide a descriptive
account of the asymmetry pattern. Local significance requires a
separate test, as discussed in Section~\ref{sec:interpretation_method}.

\begin{table}[tbp]
  \centering
  \caption{Comparison of the calibrated and generator-level
    asymmetry maps for samples of $6.4\times10^6$ decays.
    The quantities reported are the per-event correlation $\rho$
    between the estimated and true asymmetries, the
    population-weighted correlation $\rho_{\rm map}$ between
    the maps on the $\shHsNbins\times\shHsNbins$ grid, and the
    ratio of the population-weighted spreads of the calibrated
    and true maps across cells.}
  \label{tab:maps}
  \small
\begin{tabular}{lcccccc}
\toprule
 & \multicolumn{3}{c}{$K^*_2(1430)^0$, $\Delta\phi$} & \multicolumn{3}{c}{$\kappa(800)^0$, $\delta$}\\
\cmidrule(lr){2-4}\cmidrule(lr){5-7}
estimator & $\rho$ & $\rho_{\rm map}$ & spread & $\rho$ & $\rho_{\rm map}$ & spread\\
\midrule
BDT, ring & 0.83 & 0.91 & 0.76 & 0.67 & 0.78 & 0.58 \\
MLP, ring & 0.82 & 0.90 & 0.89 & 0.60 & 0.69 & 0.61 \\
BDT, progressive & 0.83 & 0.92 & 0.76 & 0.64 & 0.73 & 0.58 \\
MLP, progressive & 0.66 & 0.89 & 0.80 & 0.48 & 0.81 & 0.60 \\
quadratic ($z_{\rm full}$) & 0.84 & 0.89 & 0.84 & 0.83 & 0.88 & 0.77 \\
\bottomrule
\end{tabular}

\end{table}

\section{Conclusions and prospects}
\label{sec:conclusions}

Two model-independent unbinned approaches to testing \CP{} symmetry in multibody
decays are presented. The first uses a classifier trained on charge
labels to estimate the local asymmetry and evaluates a linear
statistic on held-out events. The second evaluates a quadratic
statistic on all events using basis functions constructed from
the phase-space coordinates alone, without using the charge
labels. Both approaches can be implemented using kinematic coordinates
alone. They yield a global $p$-value after calibration under the
null hypothesis and provide event-level scores from which
descriptive maps of the local asymmetry can be constructed,
showing its location and sign pattern across phase space. 
The same test constructions apply in different
phase-space dimensions, as illustrated by 20 \CP{}-violating
scenarios on the two-dimensional $\Dp\to K^-K^+\pi^+$ Dalitz plot
and by a five-dimensional $B^0\to K^+\pi^-\mu^+\mu^-$ benchmark.

The methods can improve on established approaches that incorporate
information about the decay dynamics. In the three-body study,
$z_{\rm full}$ attains a mean efficiency $\shRatioFull$ times
that of the binned test, whose bin boundaries are informed by the
resonant structure. In the four-body study, the MLP trained directly
on the phase-space coordinates attains a mean significance
comparable to that of the angular-moment test, which uses the
expected $K\pi$ partial-wave content. Combining the MLP with
$z_{\rm full}$ gives a mean significance $12$--$32\%$ higher than
that of the angular-moment test across the sample sizes studied,
without using an amplitude model.

The main conclusions from these study are:
\begin{enumerate}
  \item \textbf{Null calibration.}
    Holding the classifier scores fixed gives an exact conditional
    permutation test when the scores are constructed independently
    of the labels being permuted and the labels are exchangeable
    under $H_0$. The single-split, progressive cross-fitting and
    ring-training schemes give approximately standard normal
    distributions in the bulk. Ordinary cross-fitting is
    anti-conservative under fixed-score calibration. Ring training
    and the Stouffer combinations studied here have heavier upper
    tails than the normal approximation. For $z_{\rm full}$, the
    exceedance counts at the $5\sigma$ threshold are compatible
    with the normal expectation within the precision of the
    permutation study.

  \item \textbf{Statistical efficiency relative to the oracle.}
    In the local-asymmetry limit, the expected significance of
    the linear test is approximately $\rho\,\zor$, where $\rho$ is
    the correlation between the estimated and true asymmetries.
    The efficiency depends on the ability of the learner to
    represent the asymmetry and on the information available
    in the training sample. When the generator-level asymmetry
    is known, the oracle provides a common reference for
    comparing efficiencies across decay modes.

  \item \textbf{Three-body sensitivity.}
    The BDT and MLP attain the same mean efficiency,
    $\varepsilon=\shEffBdt$, which is $\shRatioBdt$ times that
    of the physics-binned test and exceeds that of the Energy
    Test. In the configurations studied, the BDT performs better
    for narrow structures and the MLP for broad scalar
    contributions. The quadratic test $z_{\rm full}$ gives the
    highest rejection rate in the comparison at a common
    one-sided $3\sigma$ false-positive rate. The physics-binned
    test remains the most efficient method without an amplitude
    model for the phase difference in the narrow $\phi(1020)$
    component.

  \item \textbf{Use of an amplitude model.}
    A basis derived from the charge-summed amplitude model raises
    the mean efficiency to $\varepsilon=\shEffAmp$. The gain
    depends on whether the basis captures the direction of the
    asymmetry. The Bonferroni combination with $z_{\rm full}$
    retains most of the gain with the full model and limits the
    loss when the component carrying the asymmetry is omitted.

  \item \textbf{Four-body sensitivity.}
    Closing the quadratic-test basis under naive time reversal
    supplies explicit T-odd components for the injected asymmetry
    and brings $z_{\rm full}$ to a sensitivity comparable to that
    of the angular-moment test. The Stouffer combination of the
    MLP and the angular-moment test attains
    $\sTenRatioMlpMomMin$--$\sTenRatioMlpMomMax$ times the mean
    significance of the moments alone. Increasing the tree depth
    from the three-body settings recovers part of the BDT
    sensitivity, particularly at the largest sample sizes.

  \item \textbf{Localisation.}
    Maps constructed from out-of-sample scores and calibrated on
    separate events reproduce the location and sign changes of
    the injected asymmetries. The score associated with the
    quadratic test gives the most faithful reconstruction of
    the asymmetry concentrated in a sparsely populated region.
    The maps are descriptive. A local significance requires a
    separate test.
\end{enumerate}

In conclusion, the proposed methods provide model-independent unbinned approaches to testing \CP{} symmetry in multibody decays with a promising sensitivity compared to existing methods, a clear calibration and qualitative localisation of asymmetries in the phase space. The approaches used in this study are given as a demonstration of the method, but further architectures are possible. Sensitivity is demonstrated in three- and four-body decays, while the methods are valid in any dimension.

\paragraph{Scope and outlook.}
The ranking of the tests can vary with the decay mode, the
structure of the asymmetry and the available sample size. The
amplitude-informed benchmarks show that incorporating information
about the decay dynamics can further improve sensitivity. A
systematic study of these gains across decay modes and of their
robustness to incomplete or imperfect amplitude models is left
for future work.

The baseline comparisons use simulated samples without background
or detector effects. Applications to data should assess sensitivity
and null calibration in the presence of backgrounds and
charge-dependent production or detection effects, and fix the test
procedure before examining the signal-sample charge asymmetry.

\acknowledgments

This work was supported by the ERC program under the grant CLIMB 101077940, by the CNPq PQ program with the grant n. 310007/2026-7, and by the FAPERJ JCNE and Pensa Rio programs with the grants n. E-26/204.482/2025 and E-26/210.818/2025.
\appendix

\section{Classifier configuration}
\label{app:classifier}

All classifiers are trained to separate the two charges without class reweighting;
Eq.~(\ref{eq:ahat}) removes the yield ratio. Hyperparameters were chosen on
pseudo-experiments excluded from all results.
\begin{itemize}
\item \textbf{BDT.} \textsc{XGBoost} with histogram-based tree construction and logistic
  loss: 100 trees of depth one, learning rate $0.05$, $L_1$ and $L_2$ penalties $0.01$
  and $1.5$ on the leaf weights, and a minimum child weight
  $\bar y(1-\bar y)\,\varphi\,n_{\rm tr}$ with $\varphi=0.2$, where $n_{\rm tr}$ is the
  size of the training sample and $\bar y$ its fraction of $\Dm$ candidates. Keeping
  the factor $\bar y(1-\bar y)=1/4$ of balanced samples would forbid every split when
  $\bar y(1-\bar y)<\varphi/2$. For the tests of the null schemes
  (Figure~\ref{fig:s1_null}), two configurations with a fixed minimum child weight
  are trained on $\Fstd$: 73 trees of depth one with learning rate $0.043$ and
  minimum child weight $583$, and 300 trees of depth four with learning rate $0.05$
  and minimum child weight $500$. The second configuration was not tuned.
\item \textbf{MLP.} Three fully connected hidden layers of 64 rectified linear units,
  standardised inputs, Adam optimiser with learning rate $10^{-3}$ and mini-batches of
  4096 events; the predicted probabilities of three initialisations are averaged. On the
  Dalitz-plot variables the $L_2$ penalty is $10^{-5}$ per event, with 40 epochs at
  $N\le4\times10^5$ and 60 at $N=1.6\times10^6$; on the richer inputs $\Fstd$ and $\Famp$
  the penalty must be larger ($10^{-4}$ at $1.6\times10^6$, $5\times10^{-4}$ at
  $4\times10^5$), scaling approximately as $1/n_{\rm tr}$. For $B^0\to K^+\pi^-\mu^+\mu^-$ the same
  architecture with penalty $10^{-5}$, 60 epochs and mini-batches of $N/40$ events
  clipped to 256--4096. Fourier-feature encodings of the inputs did not improve the
  efficiency: at these training sizes the network is limited by variance.
\item \textbf{Density networks} of $z_{\rm full}$: the same architecture, trained to
  separate the charge-summed sample from events uniform in phase space.
\end{itemize}

\section{Input features}
\label{app:features}

\paragraph{Dalitz-plot variables.} $(m^2_{13},m^2_{23})$, with the charge-conjugate
invariants for the $\Dm$ candidates.

\paragraph{$\Fstd$.} Twenty-seven functions of the phase-space position: the three
invariant masses squared and the three helicity-angle cosines, and 21 derived features
targeting the $\phi(1020)$ band in $m^2_{23}$ and the $K^*(892)^0$ band in $m^2_{13}$.
With $u=(m^2_{23}-1.039)/0.0043$ and $v=(m^2_{13}-0.802)/0.045$ (GeV$^2$ units), the
distances $\Delta_\phi=m^2_{23}-1.039$ and $\Delta_{K^*}=m^2_{13}-0.802$, and the Legendre
polynomials $P_\ell$ of the helicity cosine of each band, the derived features are:
$m^2_{13}m^2_{23}$; the squared distances to the band centres and their sum; $u/(1+u^2)$
and $v/(1+v^2)$; $m^2_{13}\cos\theta_{13}$ and $m^2_{23}\cos\theta_{23}$;
$\Delta_\phi P_\ell(\cos\theta_{23})$ and $\Delta_{K^*}P_\ell(\cos\theta_{13})$,
$\ell=1,2,3$; $P_\ell(\cos\theta)/(1+u^2)$ and $P_\ell(\cos\theta)/(1+v^2)$, $\ell=1,2$;
and $\Delta_\phi\Delta_{K^*}$ and $1/[(1+u^2)(1+v^2)]$. They use the positions and widths
of the two main vector resonances only, not their couplings or the rest of the model.

\paragraph{$\Famp$.} With the dynamical amplitudes $F_j(x)$ of the $n_c=7$ components,
a \CP{}-conserving reference amplitude $\bar{\mathcal A}=\sum_kc_kF_k$ and the \CP{}-averaged
density $m(x)$,
\begin{equation}
  \Famp=\left\{\frac{\mathrm{Re}(F_j\bar{\mathcal A}^*)}{m},
  \frac{\mathrm{Im}(F_j\bar{\mathcal A}^*)}{m}\right\}_{j=1}^{n_c},
\end{equation}
$2n_c=14$ features. For a \CP{}-violating change $c_j^\pm=c_j\pm\tfrac12\delta c_j$,
$\Acp\simeq\mathrm{Re}\big(\sum_j\delta c_jF_j\bar{\mathcal A}^*\big)/m$ to first order.

\section{Four-body phase-space variables}
\label{app:kinematics}

The phase space of the $B^0\to K^+\pi^-\mu^+\mu^-$ decay
is described by five independent kinematic variables,
\[
  x = (q^2,m^2_{K\pi},\cos\theta_K,\cos\theta_\ell,\phi).
\]
The two invariant-mass variables are defined as
\[
  q^2 = (p_{\mu^+}+p_{\mu^-})^2,
  \qquad
  m^2_{K\pi} = (p_{K^+}+p_{\pi^-})^2,
\]
where $p_i$ denotes the four-momentum of particle $i$.
The remaining three variables describe the angular
configuration of the final state, following the angular conventions defined in Ref.~\cite{LHCb2016KstMuMuAngular}:
\begin{itemize}
  \item $\theta_\ell$ is the angle between the momentum of
        the $\mu^+$ and the direction opposite to the $B^0$ momentum in the dimuon rest frame;
  \item $\theta_K$ is the angle between the momentum of the $K^+$ and the direction opposite to the $B^0$
        momentum in the $K\pi$ rest frame;
  \item $\phi$ is the signed angle between the planes defined by the hadronic and leptonic decay products in the $B^0$ rest frame.
\end{itemize}
The angular variables are collectively denoted by
$\Omega=(\cos\theta_K,\cos\theta_\ell,\phi)$, with
$\cos\theta_K,\cos\theta_\ell\in[-1,1]$ and
$\phi\in[0,2\pi]$.
For the charge-conjugate decay, the angular conventions
are chosen such that the angular distributions of the
two flavours coincide in the absence of \CP{} violation.
\section{Asymmetry maps of the benchmark samples}
\label{app:asym_maps}

Figures~\ref{fig:asym_dalitz_phase} and~\ref{fig:asym_dalitz_mag} show
the local asymmetry in the $\Dp\to K^-K^+\pi^+$ scenarios with $\zor=10$
at $N=1.6\times10^6$ (Table~\ref{tab:scenarios}). The generator-level
asymmetry $\Acp(x)$ is averaged over the events of five
pseudo-experiments in $80\times80$ cells of the Dalitz plot. The observed
charge asymmetry $(N^+-N^-)/(N^++N^-)$ is computed in a single
pseudo-experiment, in $15\times15$ cells spanning the kinematic limits,
and is shown for cells with at least 20 candidates. It includes the
integrated yield difference between the two charges. At other values of
$N$ and $\zor$, the injected differences and, to first order, the
asymmetry pattern scale as $\zor/\sqrt{N}$.

\begin{figure}[p]
  \centering
  \newcommand{\kpmm}[1]{\includegraphics[width=0.32\textwidth]{figures/asym_kpimumu/#1.pdf}}
  \kpmm{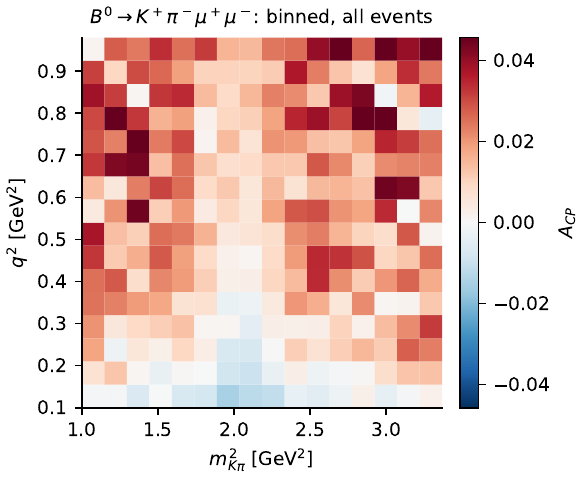}\hfill\kpmm{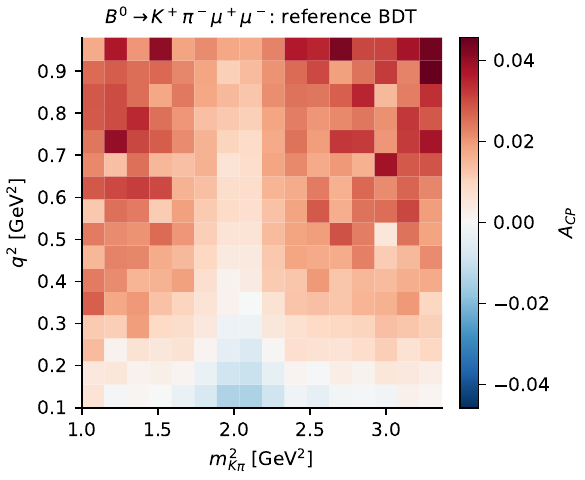}\hfill\kpmm{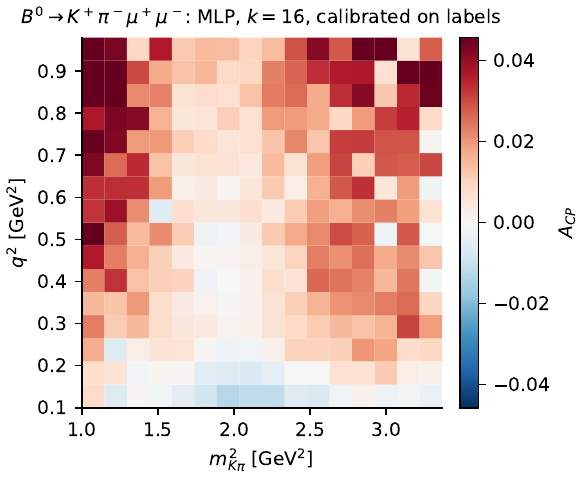}\\[2pt]
  \kpmm{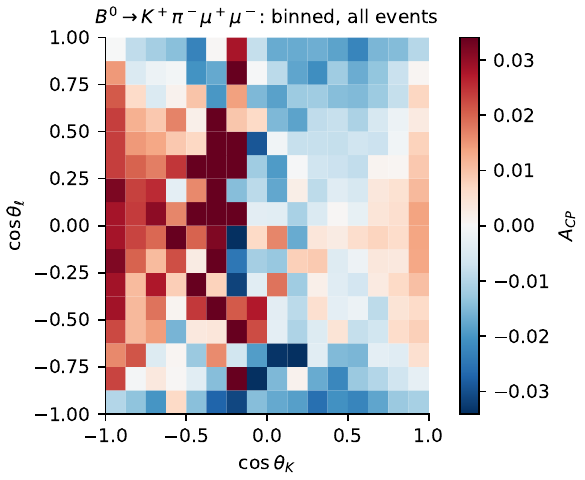}\hfill\kpmm{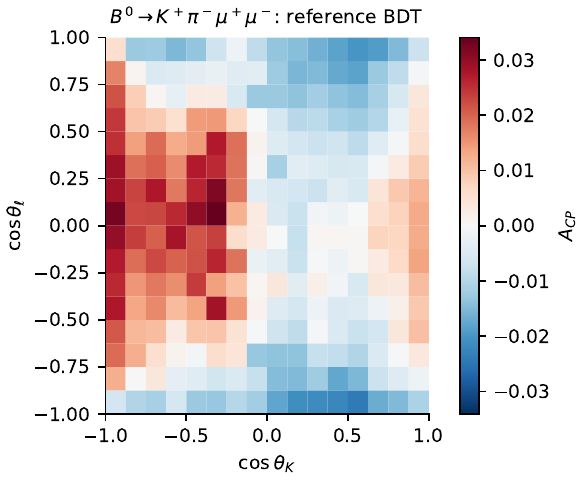}\hfill\kpmm{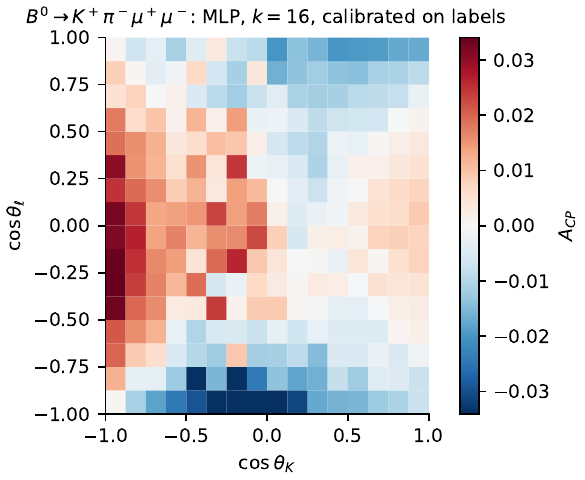}\\[2pt]
  \kpmm{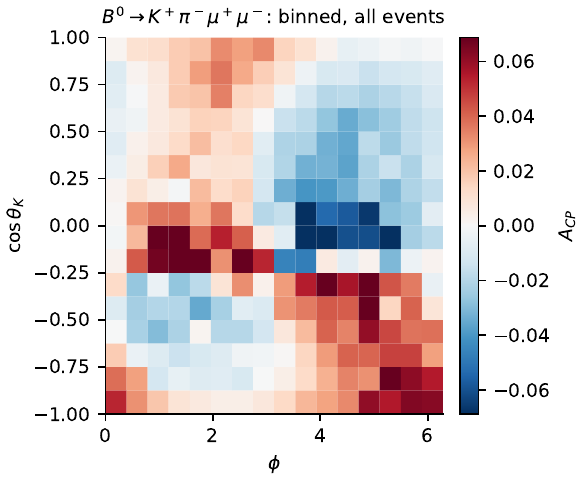}\hfill\kpmm{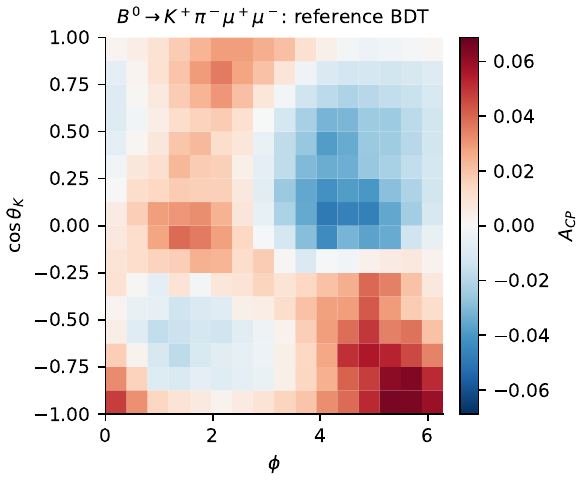}\hfill\kpmm{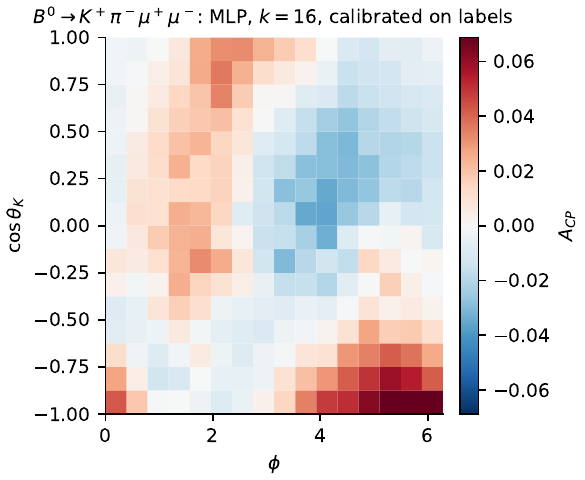}\\[2pt]
  \kpmm{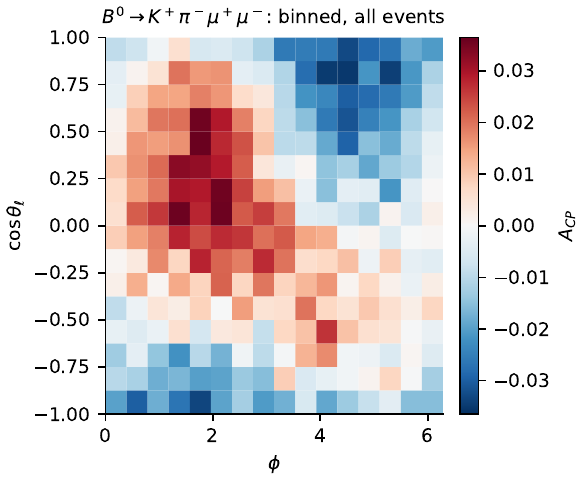}\hfill\kpmm{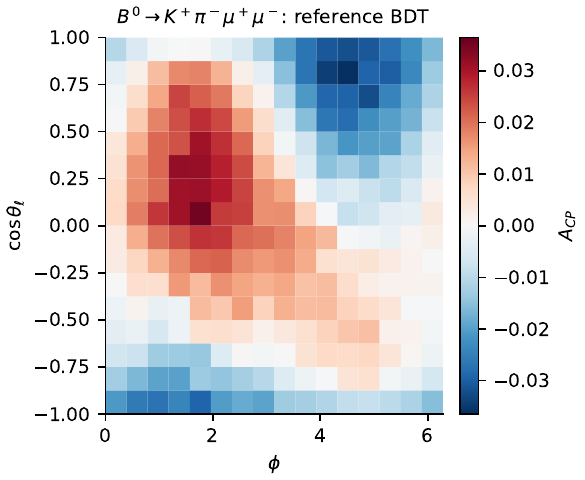}\hfill\kpmm{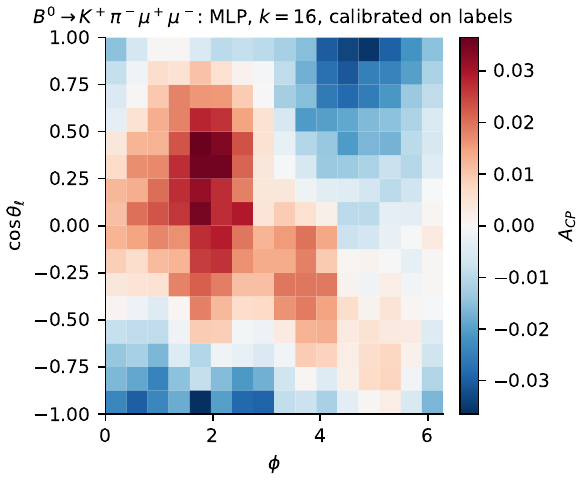}
  \caption{Two-dimensional projections of the local \CP{} asymmetry
    in the $B^0\to K^+\pi^-\mu^+\mu^-$ sample. Left: observed charge
    asymmetry of the full sample of $1.02\times10^6$ decays. Centre:
    mean estimated asymmetry from the reference BDT, each event
    being scored by the classifier trained on the other three groups
    of pseudo-experiments. Right: mean MLP score for the test samples
    with $k=16$, scaled by a single factor fitted to the observed
    asymmetries in the cells. From top to bottom:
    $(m^2_{K\pi},q^2)$, $(\cos\theta_K,\cos\theta_\ell)$,
    $(\phi,\cos\theta_K)$ and $(\phi,\cos\theta_\ell)$. The panels in
    each row share a colour scale.}
  \label{fig:asym_kpimumu}
\end{figure}

Figure~\ref{fig:asym_kpimumu} shows two-dimensional projections of the
local asymmetry in the $B^0\to K^+\pi^-\mu^+\mu^-$ sample, averaged over
the remaining phase-space coordinates in $16\times16$ cells. The
integrated yield difference is removed in all three estimates.

\newcommand{\asympair}[2]{%
  \includegraphics[width=0.32\textwidth]{figures/asym_dalitz/true_#1_#2.pdf}\hspace{0.03\textwidth}%
  \includegraphics[width=0.32\textwidth]{figures/asym_dalitz/obs_#1_#2.pdf}\\}

\begin{figure}[p]
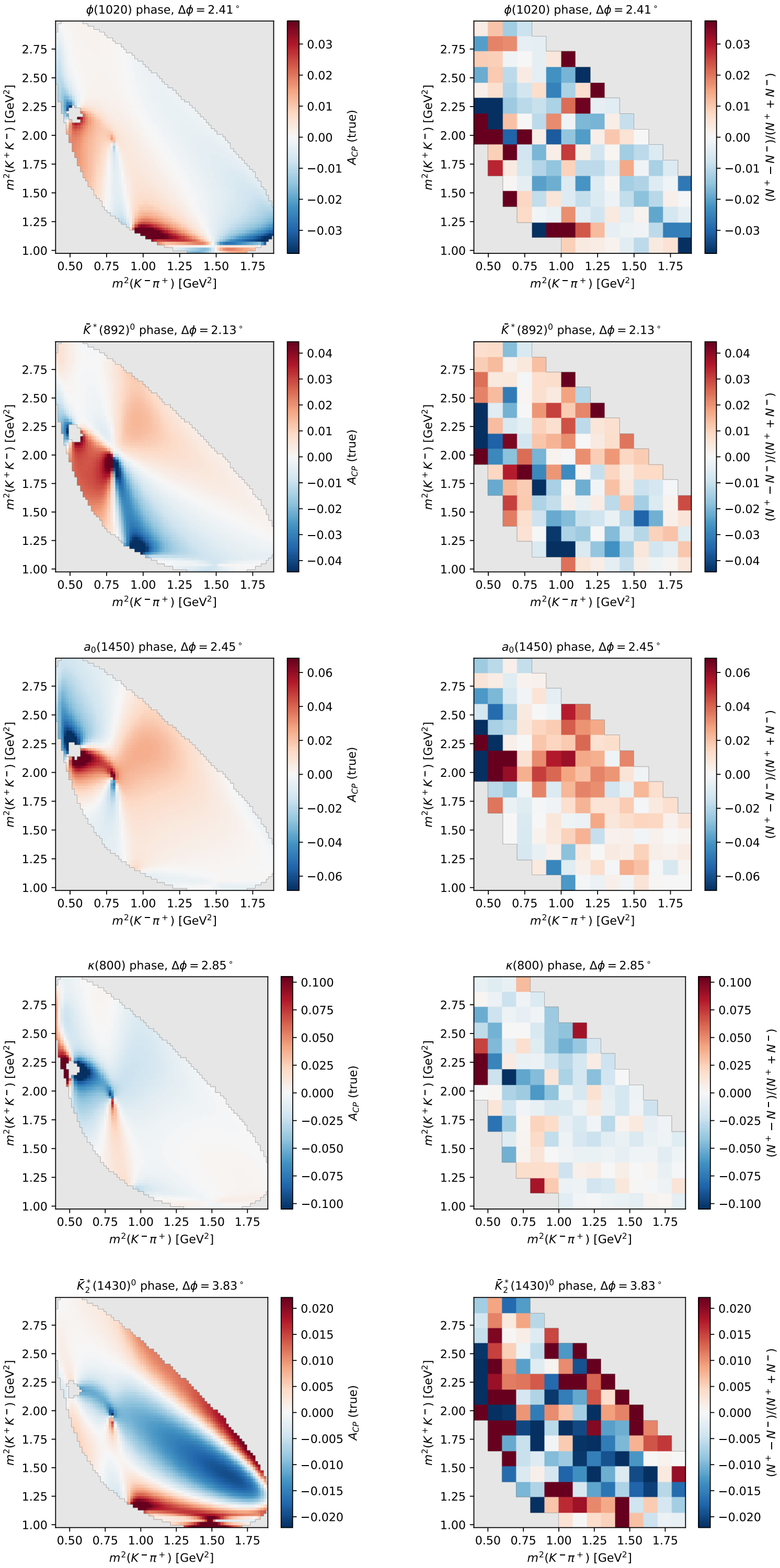

  \centering
  \asympair{phi1020}{phase}
  \asympair{Kstar892}{phase}
  \asympair{a01450}{phase}
  \asympair{kappa800}{phase}
  \asympair{K21430}{phase}
  \caption{Generator-level asymmetry $\Acp(x)$ (left) and observed
    charge asymmetry in one pseudo-experiment (right) for the
    phase-difference scenarios with $\zor=10$ at $N=1.6\times10^6$.
    From top to bottom: $\phi(1020)$, $K^*(892)^0$, $a_0(1450)^0$,
    $\kappa(800)^0$ and $K^*_2(1430)^0$. The two panels in each row
    share a colour scale.}
  \label{fig:asym_dalitz_phase}
\end{figure}

\begin{figure}[p]
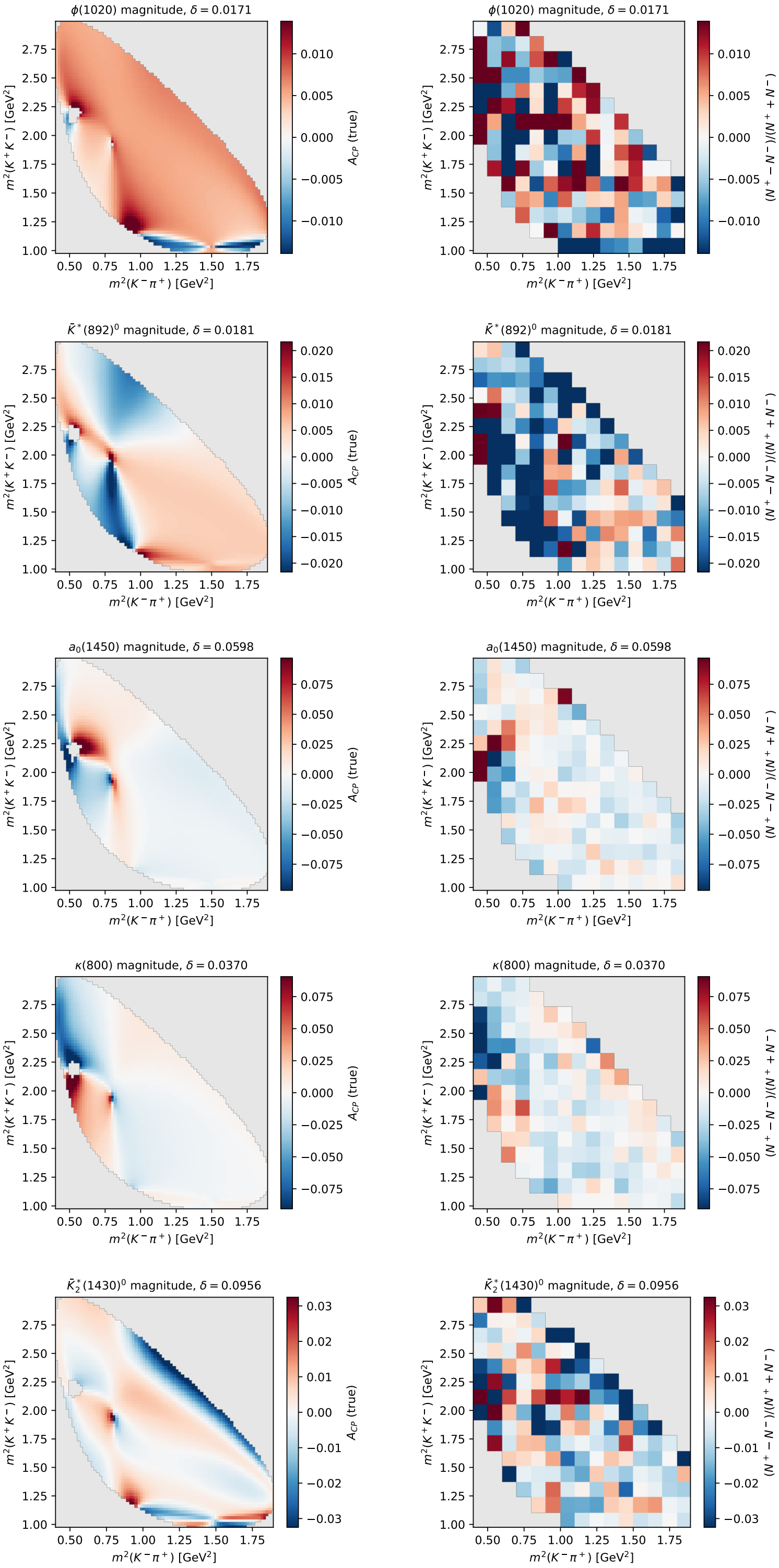

  \centering
  \asympair{phi1020}{magnitude}
  \asympair{Kstar892}{magnitude}
  \asympair{a01450}{magnitude}
  \asympair{kappa800}{magnitude}
  \asympair{K21430}{magnitude}
  \caption{As Figure~\ref{fig:asym_dalitz_phase}, for the relative
    magnitude-difference scenarios.}
  \label{fig:asym_dalitz_mag}
\end{figure}

\clearpage

\bibliographystyle{JHEP}
\bibliography{biblio.bib}

\end{document}